\documentclass[11pt,letterpaper]{article}
\usepackage[T1]{fontenc}
\usepackage{amsmath,amssymb,amsthm,mathtools}
\usepackage{newtxtext,newtxmath}
\usepackage{microtype}
\usepackage{caption}
\usepackage[letterpaper,margin=1in]{geometry}
\usepackage{booktabs,tabularx}
\usepackage{xcolor,float}
\usepackage{graphicx}
\usepackage{hyperref}
\definecolor{primary}{RGB}{20,62,115}
\hypersetup{colorlinks=true,linkcolor=primary,citecolor=primary,urlcolor=primary}
\numberwithin{equation}{section}
\newtheorem{theorem}{Theorem}[section]
\newtheorem{lemma}[theorem]{Lemma}
\newtheorem{proposition}[theorem]{Proposition}
\newtheorem{corollary}[theorem]{Corollary}
\theoremstyle{definition}
\newtheorem*{remark}{Remark}

\newcommand{\F}{\mathbb F}
\newcommand{\Z}{\mathbb Z}
\newcommand{\wt}{\operatorname{wt}}
\newcommand{\supp}{\operatorname{supp}}
\newcommand{\dist}{\operatorname{dist}}
\newcommand{\dimA}{\operatorname{dim}_{\mathrm A}}

\DeclareMathOperator{\rank}{rank}
\DeclareMathOperator{\diam}{diam}
\newcommand{\spr}{\operatorname{spr}}
\newcommand{\bd}{\partial_{\mathrm{ext}}}

\title{Saturating intrinsic geometry constraints of quantum codes}
\author{Yimin Lu\textsuperscript{1,2}, Xuzhihan Ding\textsuperscript{1,2}\\[0.4em]
\normalsize \textsuperscript{1}Yau Mathematical Sciences Center, Tsinghua University\\
\normalsize \textsuperscript{2}Qiuzhen College, Tsinghua University\\[0.3em]
\small\texttt{\href{mailto:lym23@mails.tsinghua.edu.cn}{lym23@mails.tsinghua.edu.cn}, \href{mailto:xuzhihan@example.com}{dingxzh21@mails.tsinghua.edu.cn}}}

\hypersetup{
  pdftitle={Intrinsic Bounds, Saturating Quantum Codes, and Stable Ground-State Manifold},
  pdfauthor={Yimin Lu and Xuzhihan Ding}}
\date{}
\begin{document}
\hypersetup{pageanchor=false}
\begin{titlepage}
\maketitle
\thispagestyle{empty}
\begin{abstract}
We derive intrinsic bounds on qubit stabilizer codes from their
check connectivity graphs. Finite intrinsic dimension $\beta\ge2$ and a uniform
upper ball-volume bound $O(r^\beta)$ imply
$kd^{\frac{2}{\beta-1}}=O(n)$ and
$d=O(n^{\frac{\beta-1}{\beta}})$. If a unitary gate
has uniformly bounded spread and induces a logical action
outside $\mathrm{CH}_{h-1}$, $h\leq\lfloor\beta\rfloor$ and the distance bound strengthens to
$d=O(n^{\frac{\beta+1-h}{\beta}})$ for
$3\le h\le\lfloor\beta\rfloor$.

For every $\beta\ge2$, we construct CSS families at
subdivision scales $L\to\infty$ with $n=\Theta(L^\beta)$,
$k=\Theta(L^{\beta-2})$, and $d=\Theta(L^{\beta-1})$.
These parameters saturate both general bounds. The specified check graphs have
uniform Ahlfors-$\beta$ growth and diameter $\Theta(L)$, and the
minimum intrinsic dimension over connected generating presentations
is $\beta$. The same check lists define commuting-projector
Hamiltonians. A quadratic generation bound for small stabilizers in
both Pauli sectors supplies the input for spectral stability. Under
sufficiently weak perturbations of bounded graph range, the lowest
$2^k$ eigenvalues form a ground-state manifold of splitting at most
$Cn\eta(V)e^{-cL}$ with a uniform gap.
\end{abstract}

\pagenumbering{roman}
\hypersetup{pageanchor=true}
\begingroup
\small
\linespread{0.95}\selectfont
\newcommand{\AppendixContentsStyle}{%
  \value{tocdepth}=1\relax
  \renewcommand{\numberline}[1]{Appendix~##1\enspace}%
}
\tableofcontents
\endgroup
\clearpage
\end{titlepage}
\pagenumbering{arabic}

\section{Introduction}\label{sec:intro}
Quantum error-correcting codes protect quantum information
against local noise by encoding a logical subspace into a many-body
Hilbert space~\cite{KnillLaflamme}. Since the inception of stabilizer
and topological codes~\cite{KitaevToric}, two questions have stood at
the center of the theory: what asymptotic tradeoffs govern the
fundamental \emph{code parameters} $[\![n,k,d]\!]$—relating the number
of physical qubits $n$, the number of logical qubits $k$, and the
ordinary Pauli distance $d$—and what \emph{logical gates} can be
implemented fault-tolerantly by locality-preserving operations. From
the perspective of mathematical physics, the same stabilizer generators
define frustration-free commuting-projector Hamiltonians, linking these
coding-theoretic questions directly to topological quantum order and
the spectral stability of gapped ground-state
manifolds~\cite{BHM,NSYII,DeRoeck,YinLucas}.

When the parity checks are constrained by a spatial geometry, both code
parameters and logical gates are severely restricted. In two-dimensional
Euclidean lattices, the Bravyi--Poulin--Terhal (BPT) tradeoff
$kd^2=O(n)$~\cite{BPT} limits simultaneous storage and distance, while
the Bravyi--K\"onig theorem~\cite{BravyiKoenig} confines constant-depth
local logical circuits to the $D$-th level of the Clifford hierarchy
in $D$ spatial dimensions. Yet modern quantum low-density parity-check
(qLDPC) constructions—most notably good quantum Tanner
codes~\cite{GK}—achieve constant rate and linear distance precisely by
abandoning Euclidean embeddings. To analyze both regimes on a common
footing without choosing an ambient Euclidean space, one reads geometry
directly from the code's interactions. A specified stabilizer generating
list defines the \emph{check connectivity graph} on the physical qubits,
with an edge whenever two qubits occur in the same listed check.
Graph distance then counts interaction steps, and the growth of
balls in the graph measures the number of qubits accessible within those steps. This
intrinsic description also governs logical gate spread and the range of
Hamiltonian perturbations. It distinguishes bounded check weight from
locality across many scales—controlling the size of an individual check
does not by itself control the growth of large interaction
neighborhoods—so that noninteger growth exponents capture a concrete
property of code connectivity without requiring an interpretation as a
fractional number of Euclidean coordinate directions.

Graph separators methods~\cite{BKConnectivity} initiated
the systematic study of rate--distance tradeoffs on general interaction
graphs. Lu, Fu, and Liu~\cite{Intrinsic} introduced an intrinsic
locality dimension through the family-uniform Assouad dimension of these
graphs: their Theorem~5 established $kd^{\frac{2}{\beta-1}}=O(n)$ under
strengthened Ahlfors regularity, and their Theorem~9 restricted
constant-depth graph-local logical circuits in diverging-distance
families to $\mathrm{CH}_{\lfloor\beta\rfloor}$. The present paper
develops and complements this intrinsic-locality framework by studying
how these geometric constraints can be sharpened, attained
simultaneously, and combined with spectral stability of the resulting
quantum-code Hamiltonians.

For the proof of upper bounds, we decouple the covering and volume
hypotheses. An upper bound $\vert{}B(v,r)\vert{}=O(r^\beta)$ for
$\beta\ge2$ suffices to establish both the rate--distance tradeoff
$kd^{\frac{2}{\beta-1}}=O(n)$ and the general distance bound
$d=O(n^{\frac{\beta-1}{\beta}})$, provided that the graph family also
has finite uniform intrinsic dimension (equivalently, uniform metric
doubling). Keeping the covering condition and the exponent separate accommodates irregular spheres and distinct
exponents. Logical gates introduce an additional constraint. Here
$\mathrm{CH}_1$ denotes the logical Pauli group with global phases, and
$\mathrm{CH}_{j+1}$ consists of the unitaries that conjugate every
logical Pauli into $\mathrm{CH}_j$; in particular, $\mathrm{CH}_2$ is
the Clifford group. A physical unitary $U$ has spread at most
$\sigma$ if conjugation by either $U$ or $U^\dagger$ sends operators
supported on $T$ to operators supported on its graph neighborhood
$N_\sigma(T)$. So a circuit of uniformly bounded depth and gate diameter
has uniformly bounded spread. We use $h$ for the required
order of Clifford hierarchy, with $h=2$ denoting the general problem without a gate
requirement and $h\ge3$ asking for a bounded-spread codespace-preserving
operation outside $\mathrm{CH}_{h-1}$. At higher order, such a gate
imposes a stricter distance ceiling in addition to the rate--distance
tradeoff. Throughout, \emph{code capacity} means an asymptotic tradeoff
among $n$, $k$, and $d$. All asymptotic constants are uniform only in geometry parameter.

Establishing constructive sharpness and Hamiltonian stability requires
compatibility statements beyond separate parameter and embedding
results. Subdivision~\cite{LWH,LLWH} can improve distance without
identifying the intrinsic geometry of the specified checks, while a placement
with bounded congestion can keep checks short without making its carrier
metric comparable to the actual check graph. And a large code distance
does not by itself bound how many Hamiltonian checks generate a small
stabilizer. We address these obstacles at their respective interfaces.
Lemma~\ref{lem:star} realizes the carrier metric by redundant checks
without changing the stabilizer group, yielding explicit families with
two-sided Ahlfors-$\beta$ ball estimates that identify both geometric
exponents with the prescribed value $\beta$ and simultaneously attain
both general capacity bounds for every $\beta\ge2$. For spectral
stability, Propositions~\ref{fto:prop:soundness},
\ref{uht:prop:active-soundness}, and~\ref{uht:prop:completed-soundness}
establish quadratic generation bounds for the actual listed checks,
supplying the soundness input needed for stability under graph-local
perturbations. Section~\ref{sec:proof-outline} organizes these
mathematical increments by the obstruction each removes.

\hspace{1em}

We summarize our main results in the following two theorems:
\begin{theorem}\label{thm:capacity}
Let $\{\mathcal C_m\}_{m\in\mathbb N}$ be a family of qubit stabilizer
codes with parameters $[\![n_m,k_m,d_m]\!]$ and $k_m\ge1$, and let
$G_m$ be the check connectivity graph of its specified generating list.
For $\beta\geq 2$ and $m\in\mathbb{N}_+$,
\begin{enumerate}
\item[\textnormal{(1)}] \textnormal{\textbf{Intrinsic code capacity I.}}
Assume that the graph family has \emph{finite intrinsic dimension}
and satisfies
\begin{equation}\label{eq:localized-ball-hypothesis}
 |B_{G_m}(v,r)|\le C_b r^\beta
 \qquad(v\in V(G_m),\ r\ge1),
\end{equation}
with $C_b$ independent of $m,v,r$. Then, without any gate assumption,
\begin{equation}\label{eq:localized-k-bound}
 k d^{\frac{2}{\beta-1}}\le K_{\mathrm I}n.
\end{equation}
The exponent $\beta$ in the volume bound need not equal the intrinsic
dimension of the family.

\item[\textnormal{(2)}] \textnormal{\textbf{Intrinsic code capacity II.}}
Under the same geometric assumptions as part~(1), the general
distance bound is
\[
 d^{\frac{\beta}{\beta-1}}\le K_{\mathrm{dist}}n.
\]
For an integer $3\le h\le\lfloor\beta\rfloor$, assume the existence of
a unitary logical gate $U$ with uniformly bounded spread on $G_m$ whose action on the logical codespace obeys
\begin{equation}\label{eq:joint-weak-gate}
 \overline U\notin\mathrm{CH}_{h-1}.
\end{equation}
Then
\begin{equation}\label{eq:joint-distance-bound}
 d^{\frac{\beta}{\beta+1-h}}\le K_{\mathrm{II}}n.
\end{equation}
\end{enumerate}
\end{theorem}

\begin{figure}[H]
\centering
\captionsetup{font={rm,small},skip=6pt,singlelinecheck=false}
\includegraphics{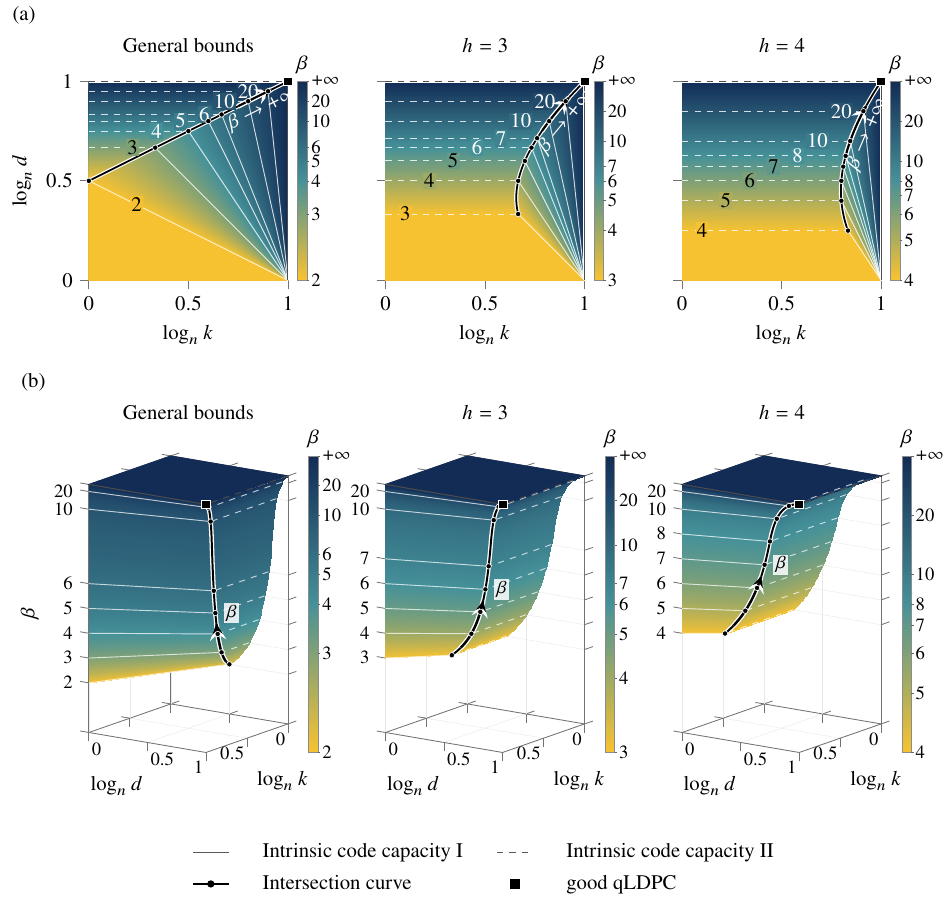}

\caption[General and gate-dependent intrinsic capacity bounds.]{General
and gate-dependent intrinsic capacity bounds. The upper row shows
contour maps, and the lower row shows the corresponding boundary
surfaces. Write $k=n^{a+o(1)}$ and $d=n^{b+o(1)}$. The solid sections
show the bound $a+\frac{2b}{\beta-1}\le1$. The dashed sections show
the distance bound $b\le\frac{\beta-1}{\beta}$ in the General bounds
column ($\beta\ge2$) and $b\le\frac{\beta+1-h}{\beta}$ in the columns
for $h=3,4$ ($\beta\ge h$).

The black curves trace the intersections of the bounds. In the
General bounds column, Theorem~\ref{thm:saturation} attains
$(a_*,b_*)=(\frac{\beta-2}{\beta},\frac{\beta-1}{\beta})$ for every
$\beta\ge2$. For $h=3,4$, the distance bound assumes a physical
unitary of uniformly bounded spread that preserves the full
codespace and induces a logical action outside $\mathrm{CH}_{h-1}$.
The intersection of the resulting upper bounds is
\[
 (a_*,b_*)=
 \left(1-\frac{2(\beta+1-h)}{\beta(\beta-1)},
              \frac{\beta+1-h}{\beta}\right).
\]
The colour coordinate is $1-\frac{2}{\beta}$ for the General bounds
and $1-\frac{h}{\beta}$ for $h=3,4$. The colours run from gold at the
smallest admissible $\beta$ to deep blue as $\beta\to+\infty$. In the
contour maps they indicate the least sampled $\beta$ allowed by both
bounds. The black squares mark the good-qLDPC limiting point $(1,1)$,
toward which the arrows point as $\beta$ increases. In the lower row,
the vertical axes label selected finite $\beta$ values, and the
dark-blue top faces show the limiting sections as $\beta\to+\infty$.}
\label{fig:intrinsic-capacity-landscapes}
\end{figure}

\begin{samepage}
\begin{remark}
Finite intrinsic dimension of the graph family is equivalent to
uniform metric doubling: every ball is covered by at most $Q$ balls
of half its radius, with $Q$ independent of the graph and the radius.
The covering constants are uniform across the family as in
Section~\ref{sec:uniform-metric-conventions} and
\cite[Proposition~1]{Intrinsic}.
For diverging-distance families of intrinsic dimension
$\beta\ge2$, Theorem~9 of~\cite{Intrinsic} already places
constant-depth graph-local logical circuits in
$\mathrm{CH}_{\lfloor\beta\rfloor}$. Here, if $d_m\to\infty$, the
presence of a gate outside $\mathrm{CH}_{h-1}$ as in part~(2)
necessarily implies
\begin{equation}\label{eq:capacity-hierarchy-order}
 h\le\lfloor\beta\rfloor.
\end{equation}
Appendix~\ref{app:polynomial-growth-hierarchy} proves a more general
statement: bounded spread and a common upper growth envelope
$\gamma(t)=o(t^{D+1})$ imply logical level $\mathrm{CH}_D$ above a
uniform finite distance threshold. No doubling or lower ball bound is
needed for this restriction. The proof only uses a uniformly bounded
buffered cover at one scale, as specified in
Lemma~\ref{const:lem:buffered-hierarchy}.
For a code with $k\ge1$, subquadratic uniform upper growth already
forces bounded distance by the two-color argument in that appendix.
\end{remark}
\end{samepage}

Figure~\ref{fig:intrinsic-capacity-landscapes} shows the intersection
of the rate--distance bound and the distance ceiling. For a given
$\beta$, the ceiling decreases with the required logical order.
The construction attains the intersection of the two general bounds
for every $\beta\ge2$.

Good quantum Tanner codes~\cite{GK} provide the seed parameters.
Subdivision transfers those parameters to local
codes~\cite{LWH,LLWH}, with log-free integer-dimensional refinements
described in~\cite[Remark~5]{LLWH}. For a prescribed exponent
$\beta$, we also need to realize the desired volume growth on the graph
of the specified checks. We route the subdivided qubits consistently
across shared spokes and use redundant checks to realize the carrier
metric. The resulting graphs have two-sided ball estimates at every
vertex, and the same exponent is minimal among connected generating
presentations.

The specified checks also define a commuting-projector Hamiltonian.
Codes on fractal geometries~\cite{FractalOrder,Brell} and examples
with growing stable degeneracy~\cite{Floating,Lavasani} provide
related physical settings. We apply the stability theorem of Yin and
Lucas~\cite{YinLucas}, building on general stability results for
local Hamiltonians~\cite{BHM,NSYII,DeRoeck}. The
application requires a generation estimate for small stabilizers in
terms of the checks included in the Hamiltonian.

At scale $L$, write $G_L$ for the check graph and $\mathcal S_L$ for
the list of positive CSS Pauli checks, with multiplicities retained.
Define
\begin{equation}\label{fto:eq:hamiltonian}
 H_L^0=\sum_{g\in\mathcal S_L}\frac{I-g}{2}.
\end{equation}
Write $P_L^0$ for the ground-space projector. A perturbation of
graph range $R_V<\infty$ has the form
\begin{equation}\label{fto:eq:perturbation}
 V_L=\sum_{\varnothing\ne X\subseteq V(G_L)}v_{L,X},\qquad
 \diam_{G_L}X\le R_V,\qquad
 \eta(V_L)=\sup_q\sum_{X\ni q}\|v_{L,X}\|,
\end{equation}
with self-adjoint terms $v_{L,X}$ supported on $X$. Let $E_j(t)$
denote the eigenvalues of $H_L^0+tV_L$ in nondecreasing order,
counting multiplicity.

\begin{theorem}
\label{thm:saturation}\label{fto:thm:stability}
For every $\beta\ge2$, there is an infinite family
$\{\mathcal C_m\}$ of CSS codes with parameters
$[\![n_m,k_m,d_m]\!]$ and ordinary Pauli distance $d_m$. The specified
generating lists have uniformly bounded weight and degree.

\begin{enumerate}
\item[\textnormal{(1)}] \textbf{Code parameters and geometry.}
For $L_m\to\infty$, their check connectivity graphs are
connected and satisfy
\begin{equation}\label{eq:balls}
 \diam G_m=\Theta(L_m),\qquad
 |B_{G_m}(v,r)|=\Theta(r^\beta)\quad(1\le r\le\diam G_m)
\end{equation}
uniformly at every vertex. The chosen presentation and the
minimum over connected generating presentations both have uniform
intrinsic dimension $\beta$. The code parameters obey
\begin{equation}\label{eq:parameters}
 n_m=\Theta(L_m^\beta),\qquad
 k_m=\Theta(L_m^{\beta-2}),\qquad
 d_m=\Theta(L_m^{\beta-1}).
\end{equation}
In particular,
\begin{equation}\label{eq:main-saturation}
 k_m d_m^{\frac{2}{\beta-1}}=\Theta(n_m),\qquad
 d_m^{\frac{\beta}{\beta-1}}=\Theta(n_m).
\end{equation}

\item[\textnormal{(2)}] \textbf{Hamiltonian stability.}
\label{sec:hamiltonian-result}
Omitting $m$, the Hamiltonian
\eqref{fto:eq:hamiltonian} satisfies
\begin{equation}\label{uni:eq:exact-degeneracy}
 \ker H_L^0=\mathcal C_L,\qquad
 \dim\ker H_L^0=2^{k},\qquad \operatorname{gap}(H_L^0)\ge1.
\end{equation}
For some $c_0>0$, every ball $B_{G_L}(v,c_0L)$ is correctable, and
the ground-space projector satisfies
\begin{equation}\label{fto:eq:indistinguishability}
 P_L^0 O P_L^0=c_O P_L^0
 \quad\text{if }\supp(O)\subseteq B_{G_L}(v,c_0L).
\end{equation}
For each $R_V$ there are constants $\eta_0,C,c>0$, uniform in $L$
and $V_L$, such that for all sufficiently large $L$ and
$\eta(V_L)\le\eta_0$ the ground-state manifold is uniformly gapped and has degeneracy $2^{k}$
for every $t\in[0,1]$, with
\begin{equation}\label{fto:eq:band}
 E_{2^{k}}(t)-E_1(t)\le Cn_L\eta(V_L)e^{-cL},\qquad
 E_{2^{k}+1}(t)-E_{2^{k}}(t)\ge\frac{1}{2}.
\end{equation}
The splitting tends to zero as $L\to\infty$.
\end{enumerate}
\end{theorem}

Therefore, we exhibit an exceptional stable gapped phase of matter on fractal geometry via combination of local indistinguishability, preserved degeneracy of the ground states,
exponentially suppressed splitting, and a uniform spectral gap. The construction gives these
properties while saturating both general intrinsic bounds.

\section{Technical overview}
\label{sec:proof-outline}\label{sec:preliminaries}
\label{sec:uniform-metric-conventions}\label{sec:gate-conventions}

The check graph enters both the capacity proofs and the construction.
For the bounds, its covering and volume estimates determine the size
of correctable regions. In the construction, the generating list
realizes a prescribed graph and supplies the terms of the Hamiltonian.

\subsection{Definitions and conventions} A qubit stabilizer code
with parameters $[\![n,k,d]\!]$ encodes $k$ logical qubits into $n$
physical qubits. Its ordinary Pauli distance $d$ is the minimum
weight of a nontrivial logical Pauli. Scalar multiples of
stabilizers are trivial. For a listed generating set
$\mathcal S$, the \emph{check connectivity graph} $G(\mathcal S)$
has one vertex per physical qubit and joins two vertices exactly when
a listed generator acts on both. Each edge has length one. This is the
actual graph of the chosen presentation, distinct from the bipartite
Tanner graph used later in the general construction. All neighborhoods,
ball volumes, and physical gate ranges refer to this graph.

\begin{samepage}
A CSS code is specified by matrices $H_X,H_Z$ satisfying
$H_XH_Z^{\mathsf T}=0$ over $\F_2$ and encodes
$k=n-\rank H_X-\rank H_Z$ logical qubits. 
The bipartite Tanner graph records checks and qubits as separate
vertices. We use that incidence structure in the general construction,
while the check connectivity graph above supplies the metric for all
ball, gate-spread, and perturbation statements.
\end{samepage}

All balls are closed, and distances are ambient graph distances even
when a subset is under discussion. Uniform constants are independent
of the family index. A set is strictly $R$-separated
when distinct points have distance greater than $R$.

Following~\cite{Intrinsic}, define the intrinsic dimension of a
presentation family by
\begin{equation}\label{eq:assouad}
 \dimA(G_m)=\inf\left\{s:
 N_r(B_{G_m}(q,R))\le C_s\left(\frac{R}{r}\right)^s
 \text{ for all }m,q,\ 0<r<R\right\},
\end{equation}
where $N_r$ is the minimum number of radius-$r$ balls in a cover and
$C_s$ is independent of $m,q,r,R$.  For a disconnected graph, graph distance between
distinct components is $+\infty$, where balls and the uniform covering condition
are understood componentwise. The truncated metric used below is finite.

Finite uniform intrinsic dimension means that the infimum in
\eqref{eq:assouad} is finite, without requiring its value to be attained.
It is equivalent to the existence of $Q\ge2$ such that
\begin{equation}\label{eq:uniform-intrinsic-cover}
 N_{\frac{r}{2}}(B_{G_m}(v,r))\le Q
 \qquad(m\in\mathbb N,\ v\in V(G_m),\ r>0).
\end{equation}
Indeed, any admissible finite exponent $s$ gives this condition with
$Q\ge C_s2^s$. Conversely, iterating \eqref{eq:uniform-intrinsic-cover}
gives
\[
 N_r(B_{G_m}(v,R))
 \le Q^{\lceil\log_2(\frac{R}{r})\rceil}
 \le Q(\frac{R}{r})^{\log_2 Q}\qquad(0<r<R).
\]
Thus uniform metric doubling is equivalent to finite intrinsic
dimension.

In addition to the dimension
of the specified presentation, we consider the infimum of the dimension
over all connected generating presentations of the same stabilizer
groups:
\begin{equation}\label{eq:min}
 \beta_0=\inf_{(\mathcal S_m)}\dimA(G_m(\mathcal S_m)).
\end{equation}

The connected presentations constructed below have uniform
Ahlfors-$\beta$ counting bounds. These imply finite intrinsic
dimension, and the upper estimate extends beyond the diameter
because larger balls contain the whole graph.
In general, Theorem~\ref{thm:capacity} assumes finite intrinsic
dimension together with a family-uniform upper ball-volume bound of
exponent $\beta\ge2$. Evaluating \eqref{eq:assouad} at radius
$\frac12$ counts vertices, so every $\beta\ge2$ above the
covering-dimension infimum $\gamma$ is available. At $\beta=\gamma$,
the theorem applies if the upper-volume bound holds at that exponent.

The gate-dependent bound uses the Clifford hierarchy on the
logical qubits. Let $\mathrm{CH}_1$ be the logical Pauli group
including global phases, and define
\[
 \mathrm{CH}_{j+1}
 =\{U:UPU^\dagger\in\mathrm{CH}_j
       \text{ for every logical Pauli }P\}.
\]
In particular, $\mathrm{CH}_2$ is the Clifford group. A physical
unitary $U$ is codespace-preserving if it maps the entire code
subspace onto itself. The hierarchy condition in
Theorem~\ref{thm:capacity} concerns the induced logical unitary on
that subspace. The spread of $U$ is at most $\sigma$ if
conjugation by each of $U$ and $U^\dagger$ sends operators supported
in $T$ to operators supported in $N_\sigma(T)$.

\subsection{Proof strategy of main results} For the intrinsic capacity bounds, Section~\ref{sec:localized-bound} first uses upper growth and uniform
doubling to obtain correctability estimates. For a ball of radius
$R$, the proof orders the vertices of a slightly larger ball. The
separator-last ordering controls the frontiers of its prefixes within
that ball, and shell averaging bounds the additional boundary in the
full check graph. Together these estimates
yield correctable balls at a scale $R\asymp d^{\frac{1}{\beta-1}}$
(Lemmas~\ref{lem:capacity-grow} and~\ref{lem:capacity-balls}).
From two independent partitions,
Lemma~\ref{lem:capacity-two-regions} obtains two correctable regions
whose union leaves $O(\frac{n}{R^2})$ qubits. Correctability
decouples the logical reference from either region. Purity and
subadditivity then bound $k$ by the size of the complement. Applying the separator ordering to the whole
graph also gives the general distance bound, since the entire graph
cannot be correctable when $k\ge1$.

For the gate-dependent bound, take an integer $h$ with
$3\le h\le\lfloor\beta\rfloor$ and assume a codespace-preserving physical
unitary of uniformly bounded spread whose logical action
lies outside $\mathrm{CH}_{h-1}$.
The random-field and occupation estimates in
Lemmas~\ref{const:lem:explicit-gaussian}
and~\ref{const:lem:explicit-occupation} allow us to choose a single
edge-Lipschitz map into $\mathbb Z^{h-1}$ whose fibers all have size
$O(n^{1-\frac{h-1}{\beta}})$
(Lemma~\ref{const:lem:quantified-map}). The lattice pieces and their
buffers contain a bounded number of sites. The fiber estimate and
the edge-Lipschitz property therefore give the same order of size
bound for each buffered piece in the graph. If $d$ exceeds this
bound, each piece is correctable. Pieces of one color stay separated
after buffering, so their union is correctable by
Lemma~\ref{const:lem:separated-union}. Cleaning and nested
commutators then put the logical action in $\mathrm{CH}_{h-1}$
(Lemma~\ref{const:lem:buffered-hierarchy}), contrary to the gate
hypothesis. Appendix~\ref{app:polynomial-growth-hierarchy} derives a
qualitative hierarchy restriction from a uniform upper-growth
envelope and bounded spread once $d$ exceeds a uniform threshold.

To attain the powers in the general bounds, Section~\ref{app:code}
uses the square-lattice toric code at $\beta=2$ and subdivides
quantum Tanner codes for $\beta>2$.
Section~\ref{sec:seed-data} identifies the primal and dual local-code
data, verifies the labeled-edge pairings, and checks the connected
links. In the subdivided code, every logical class has a representative
on the repetition stars, which preserve the seed logical classes.
The star sizes and the uniform weight cost of cleaning give the distance scaling.

To control the metric of the specified presentation, the routing in
Section~\ref{app:carrier} agrees across shared spokes and gives each
carrier cell a nonempty fiber of uniformly bounded size.
The added checks make each cell fiber a clique and join all pairs
of qubits across fibers of intersecting cells
(Lemma~\ref{lem:star}). The comparison of graph and carrier
distances, together with the fiber bounds, transfers the two-sided
ball estimates to the actual check graph.
Proposition~\ref{sat:prop:minimum-dimension} then shows that the
chosen presentation attains the minimum intrinsic dimension
among connected generating presentations.

Those same check lists define the commuting-projector
Hamiltonians. The redundant checks in the Tanner construction
also enter with positive penalties.
The correctable-ball estimate at
$d=\Theta(L^{\beta-1})$ gives local indistinguishability out to a
radius proportional to $L$. Stability additionally requires
generation of small stabilizers by the listed checks.
For the Tanner subdivision, Lemma~\ref{fto:lem:grid} bounds the
coefficients that differ from a common grid background.
Proposition~\ref{fto:prop:soundness} matches the backgrounds
across spokes. Subtracting the common backgrounds from the check
coefficients changes their output by a repeated seed vector. The
boundary trace and the weight cutoff give weight less than $L$
for that difference. Since every nonzero repeated seed vector has
weight at least $L$, the modified coefficients give the same
stabilizer. The toric endpoint uses local fillings. In both cases,
Proposition~\ref{uht:prop:completed-soundness} expresses any weight-$w$
stabilizer with $w<d_c=c_*L$ as a product of $O(w^2)$ listed checks,
with a uniform constant and both Pauli sectors covered.

The proof of Proposition~\ref{uni:prop:stability-bridge} uses the
effective distance $d_s=\min(d,d_c)=\Theta(L)$ in the stability
theorem. It checks the grouped penalty weights, bounds the filling
sum using the linear lower bound on the filling sequence $y_t$
and polynomial ball growth, and controls the syndrome-resolved
perturbation norm by the graph-local norm. For sufficiently weak perturbations of fixed
graph range, these estimates give a ground-state manifold of degeneracy $2^k$
with exponentially suppressed splitting and a uniform gap.

Section~\ref{sec:discussion} discusses the parameter and stability
scales. Appendix~\ref{app:energy-barriers} treats the logical Pauli
energy barriers.

\section{Intrinsic code capacity bounds}\label{sec:localized-bound}
  Section~\ref{sec:capacity-separators}
uses separators to find correctable balls. Two independent
partitions and an entropy bound then give Theorem~\ref{thm:capacity}(1).
The same separator ordering on the whole graph gives the general
distance bound in part~(2), since the whole graph is not correctable
when $k\ge1$. Section~\ref{const:sec:gaussian}
constructs a lattice map with small fibers for the second claim of
Theorem~\ref{thm:capacity}(2). If $d$ exceeds the bound on the size of
a buffered piece, the buffered color classes are correctable. Cleaning
and successive commutators then force the logical action into
$\mathrm{CH}_{h-1}$, contrary to the gate hypothesis.

\subsection{General intrinsic bound}\label{sec:capacity-separators}

For a prefix $P$ of an ordered region $W$, the internal boundary
$\bd^{G[W]}P$ consists of the vertices in $W\setminus P$ adjacent to
$P$. A recursive ordering bounds this part of the boundary.
Correctability uses the boundary in the full graph, so the ball
argument below also controls neighbors outside $W$.

All balls are closed and distances are ambient graph distances.
A set is \emph{strictly $R$-separated} if distinct points have
distance greater than $R$. Choose the family-uniform constants
$Q\ge2$ in \eqref{eq:uniform-intrinsic-cover} and $C_b\ge1$ in
\eqref{eq:localized-ball-hypothesis}.

Three applications of doubling cover a radius-$3R$ ball by at most
$M=\lceil Q^3\rceil$ balls of radius $\frac{3R}{8}$, each containing
at most one point of a strictly $R$-separated set. We use this
packing bound here and in the two-region partition. Write
$V_\beta=2^\beta C_b$, so a radius-$2R$ ball has at most
$V_\beta R^\beta$ vertices when $R\ge1$.

\begin{lemma}\label{lem:separator}
Under the geometric hypotheses of Theorem~\ref{thm:capacity}, every
$a$-vertex subgraph has a separator of size at most $K a^c$, where
$c=\frac{\beta-1}{\beta}>0$, leaving components of size at most $\frac{a}{3}$.
One may take $K=2M(3V_\beta)^{\frac{1}{\beta}}$.
\end{lemma}
\begin{proof}
Choose a maximal strictly $R$-separated set of centers in the given
subgraph, using ambient distances and a $R\ge1$. Their
radius-$R$ balls cover its vertices. Independently choose each
$t_z$ uniformly in $[R,2R]$ and delete $v$ if
$|\dist(v,z)-t_z|\le1$ for some center $z$. Only the at most $M$
centers within $2R+1\le3R$ can affect $v$. Each contributes
probability at most $\frac{2}{R}$, so some realization deletes
at most $\frac{2Ma}{R}$ vertices.

Along an edge between undeleted vertices, membership in each sampled
ball is constant because distances change by at most one. Assign
each surviving vertex to the first sampled ball containing it.
Each remaining component then lies in one radius-$2R$ ball, with
at most $C_b2^\beta R^\beta$ vertices.

For $a\ge3V_\beta$, take $R=(\frac{a}{3V_\beta})^{\frac{1}{\beta}}$.
The component size is at most $\frac{a}{3}$, and the number of
deletions is at most $\frac{2Ma}{R}=Ka^{1-\frac{1}{\beta}}$.
For $a<3V_\beta$, delete every vertex and use
$a\le(3V_\beta)^{\frac{1}{\beta}}a^{1-\frac{1}{\beta}}$.
\end{proof}

\begin{lemma}\label{lem:capacity-order}
Every induced region $W$ of size $a$ has a vertex ordering such that
every prefix $P$ has internal exterior boundary at most
\begin{equation}\label{eq:capacity-frontier}
 |\bd^{G[W]}P|\le F a^c,\qquad
 F=\frac{K}{1-3^{-c}}.
\end{equation}
\end{lemma}
\begin{proof}
Choose a separator as in Lemma~\ref{lem:separator}, order each
component recursively, and put the separator last. While the
ordering is inside a component, the unvisited neighbors of the
prefix lie in the separator or in that component's internal
boundary. Completed components have no edges to untouched
components. While the separator itself is being ordered, the
unvisited neighbors lie in the part of the separator still to
be ordered. Let $f(t)$ be the largest frontier in these
orderings of regions with at most $t$ vertices, with $f(t)=0$ for
$t<1$. The component size bound gives
$f(a)\le Ka^c+f(\frac{a}{3})$. Summing the geometric series gives
\eqref{eq:capacity-frontier} with
$F=\frac{2M(3V_\beta)^{\frac{1}{\beta}}}{1-3^{-c}}$.
\end{proof}

The induction that grows a correctable prefix uses its exterior
boundary $\bd^G P$ in the whole graph. The expansion lemma of Baspin
and Krishna lets a correctable prefix $P$ absorb a disjoint
correctable region containing $\bd^G P$. Start with a normalizer
Pauli supported in the union of $P$ and that region. Cleaning
off $P$ uses only generators meeting $P$, whose supports lie
in $P\cup\bd^G P$. The cleaned Pauli is therefore supported in
the region being absorbed. If the next vertex is
separated from $P$, the union lemma applies to $P$ and that
singleton~\cite[Lemmas~5--6]{BKConnectivity}.

\begin{lemma}
\label{lem:capacity-grow}
Assume $d\ge2$. If a region $W$ admits a vertex ordering for which every prefix has
$|\bd^G P|<d$, then $W$ is erasure-correctable.
\end{lemma}
\begin{proof}
Induct on the prefixes, starting with the empty set. Suppose $P$ is
correctable and $v$ is the next vertex. If $v$ is adjacent to $P$,
then $\bd^G P$ is correctable because its size is less than $d$.
The expansion lemma makes $P\cup\bd^G P$ correctable, hence so is
its subset $P\cup\{v\}$. If $v$ is not adjacent to $P$, use the
union lemma for $P$ and the correctable singleton $\{v\}$.
\end{proof}

A slightly larger ball gives room to apply the prefix criterion.
Averaging its radius contributes $V_\beta R^{\beta-1}$ to the
frontier bound. The separator ordering contributes
$F V_\beta^c R^{\beta-1}$. Define their common coefficient by
\[
 C_*=F V_\beta^c+V_\beta
    =2^\beta C_b\left(1+
       \frac{2M3^{\frac{1}{\beta}}}{1-3^{\frac{1}{\beta}-1}}\right)>1.
\]
\begin{lemma}
\label{lem:capacity-balls}
For every integer $R\ge1$,
\begin{equation}\label{eq:capacity-correctable-balls}
 d>C_*R^{\beta-1}\quad\Longrightarrow\quad
 B(x,R)\text{ is correctable for every }x.
\end{equation}
\end{lemma}
\begin{proof}
For integer $t$, the exterior boundary of $B(x,t)$ is exactly
$S(x,t+1)$. Average over $t=R,\ldots,2R-1$:
\begin{align*}
 \sum_{t=R}^{2R-1}|\bd^G B(x,t)|
 &=|B(x,2R)|-|B(x,R)|\\
 &\le C_b2^\beta R^\beta.
\end{align*}
There is therefore an outer ball $W=B(x,t)\supseteq B(x,R)$ with
\[
 |W|\le C_b2^\beta R^\beta,\qquad
 |\bd^G W|\le C_b2^\beta R^{\beta-1}.
\]
Order $W$ using Lemma~\ref{lem:capacity-order}. For every prefix $P\subseteq W$,
\[
 \bd^G P\subseteq\bd^{G[W]}P\cup\bd^G W.
\]
Consequently
\[
 |\bd^G P|\le
 \bigl[F(C_b2^\beta)^c+C_b2^\beta\bigr]R^{\beta-1}.
\]
The coefficient is $C_*$. Under the distance hypothesis,
Lemma~\ref{lem:capacity-grow} makes $W$ correctable.
Its subset $B(x,R)$ is therefore correctable.
\end{proof}

A random partition gives a correctable region away from its
boundary bands. A second independent partition covers all but
the intersection of the two boundary sets.
\begin{lemma}
\label{lem:capacity-two-regions}
Fix an integer $R\ge4$. Suppose every radius-$3R$ ball is correctable.
There is a partition
\[
 V(G)=A_1\sqcup A_2\sqcup C
\]
such that $A_1,A_2$ are correctable and $|C|\le \frac{C_Q n}{R^2}$.
Here $C_Q=81\binom{M}{2}$ is explicit.
\end{lemma}
\begin{proof}
Use the ball sampling in Lemma~\ref{lem:separator} on $V(G)$.
Choose a maximal strictly $R$-separated net, sample each radius
independently and uniformly in $[R,2R]$, and assign each vertex
to the first sampled ball containing it. Put $v$ in $J$ if some
center $z$ with sampled radius $t_z$ satisfies $|d_G(v,z)-t_z|\le1$.
At most $M$ centers can affect $v$, and for each one the condition
restricts $t_z$ to an interval of length at most two. Thus
$\Pr(v\in J)\le\frac{2M}{R}$.
Adjacent vertices outside $J$ belong to the same cluster, since
they have identical membership in every sampled ball.

For two independent samplings with boundary sets $J_1,J_2$, put
\[
 A_1=V(G)\setminus J_1,\qquad A_2=J_1\setminus J_2,\qquad
 C=J_1\cap J_2.
\]
For each $i$, the set $A_i$ avoids $J_i$. Its subsets in distinct
clusters of partition $i$ are nonadjacent. Each such subset lies
in a radius-$2R$ ball, hence in a radius-$3R$ ball, which is
correctable by hypothesis. Lemma~\ref{const:lem:separated-union}
then makes $A_i$ correctable. Independence gives
\[
 \mathbb E|C|
 \le \frac{4M^2n}{R^2}
 \le \frac{C_Qn}{R^2},
\]
with the last inequality following from $C_Q=81\binom{M}{2}$
and $M\ge8$. Some realization attains this bound.
\end{proof}

\begin{proof}[\normalfont\textbf{Proof of Theorem~\ref{thm:capacity}}]
The two-region partition requires correctability of radius-$3R$
balls. With the ball constant $C_*$, this holds for
$R<x=\frac{1}{3}(\frac{d}{C_*})^{\frac{1}{\beta-1}}$. Use $C_Q$
from the partition lemma and take $K_{\mathrm I}=9(1+\sqrt{C_Q})^2 C_*^{\frac{2}{\beta-1}}$.
If $x\le1+\sqrt{C_Q}$, the inequality $k\le n$ gives
\[
 \frac{kd^{\frac{2}{\beta-1}}}{n}\le d^{\frac{2}{\beta-1}}
 =9C_*^{\frac{2}{\beta-1}} x^2\le9(1+\sqrt{C_Q})^2C_*^{\frac{2}{\beta-1}}=K_{\mathrm I}.
\]
Otherwise choose $R=\lceil x\rceil-1$. The packing choice $Q\ge2$
gives $C_Q=81\binom{M}{2}>9$. Thus $R\ge4$, $x-1\le R<x$, and
\[
 C_*(3R)^{\beta-1}<C_*(3x)^{\beta-1}=d.
\]
Lemma~\ref{lem:capacity-balls} makes every radius-$3R$ ball
correctable. Lemma~\ref{lem:capacity-two-regions} supplies
$V(G)=A_1\sqcup A_2\sqcup C$ with correctable $A_1,A_2$
and $|C|\le \frac{C_Qn}{R^2}$.
We use the entropy argument of Bravyi, Poulin, and Terhal
\cite[Eqs.~(12)--(14)]{BPT}. Purify the maximally mixed code state
with a $k$-qubit reference $R_{\rm ref}$.
By Lemma~\ref{const:lem:pauli-correctability}, correctability
decouples that reference from either $A_i$. For each $i=1,2$,
decoupling gives
$S(R_{\rm ref}A_i)=k+S(A_i)$. Purity identifies this entropy
with $S(A_{3-i}C)$, so subadditivity gives
\[
 k+S(A_1)\le S(A_2)+S(C),\qquad
 k+S(A_2)\le S(A_1)+S(C).
\]
Hence $k\le S(C)\le|C|\le \frac{C_Qn}{R^2}$. As $\frac{x}{x-1}$ decreases for
$x>1$ and $x>1+\sqrt{C_Q}$,
\[
 \frac{kd^{\frac{2}{\beta-1}}}{n}
 \le9C_QC_*^{\frac{2}{\beta-1}}\left(\frac{x}{R}\right)^2
 \le9C_QC_*^{\frac{2}{\beta-1}}\left(\frac{x}{x-1}\right)^2
 <9(1+\sqrt{C_Q})^2C_*^{\frac{2}{\beta-1}}=K_{\mathrm I}.
\]
This proves the finite-size bound in both cases. The choice
$\lceil x\rceil-1$ preserves the strict correctability inequality
even when $x$ is an integer.

Apply Lemma~\ref{lem:capacity-order} directly to
$W=V(G)$. Its internal and global exterior boundaries coincide,
so every prefix satisfies $|\bd^G P|\le Fn^c$. If $d>Fn^c$,
Lemma~\ref{lem:capacity-grow} makes the whole graph correctable,
contradicting $k\ge1$. Hence we can take
$K_{\mathrm{dist}}=F^{\frac{\beta}{\beta-1}}$ and obtain
\[
 d\le Fn^c,\qquad d^{\frac{\beta}{\beta-1}}\le
 F^{\frac{\beta}{\beta-1}}n=K_{\mathrm{dist}}n.
\]

\end{proof}

\subsection{Gate-dependent distance bound}
\label{const:sec:gaussian}
\label{const:sec:hierarchy}

The gate-dependent bound will use a map into $\mathbb Z^p$ with
$p=h-1$. A bound on each fiber will control how many qubits a
bounded lattice piece pulls back to. We construct the map for any
integer $1\le p<\beta$ under the same doubling and upper-volume
constants $Q,C_b$.

Rounding a Lipschitz field at scale proportional to
$n^{-\frac{1}{\beta}}$ gives the map. The number of samples in each
rounding cell is controlled by the smoothed occupation density,
which places a Gaussian of mass $\frac1n$ at each field value.
One independent half of the field controls joint densities in
$L^\infty$, and the other controls their mixed finite differences
in $L^1$. Convolution gives the point and increment moments
needed to bound occupation throughout the target cube in a single
realization. Field norms and Lipschitz bounds
use the target
$\ell_\infty$ norm. Increments of occupation densities use the
Euclidean norm.

Write $n=|V|$ and normalize by
\[
 R=n^{\frac{1}{\beta}},\qquad \ell=R^{-1},\qquad
 \rho(x,y)=\min\{R^{-1}d_G(x,y),1\},\qquad
 \mu=\frac1n\sum_{x\in V}\delta_x.
\]
Vertices in distinct components have $d_G(x,y)=\infty$, hence
$\rho(x,y)=1$. Thus $\rho\le1$ and distinct vertices have distance
at least $\ell$. We choose nets in $\rho$. At a given vertex,
only tents from its original component can be nonzero.
For $0\le r<1$, the $\rho$-ball has graph radius $Rr$ and is a
singleton below the original unit scale. The upper counting
bound and $n=R^\beta$ give
\begin{equation}\label{const:eq:upper-normalized-mass}
 \mu(B_\rho(x,r))\le C_b(r+\ell)^\beta
 \qquad(0\le r\le1).
\end{equation}
At $r=1$, use $\mu(V)=1$ and $C_b\ge1$. For the packing
estimate on nonzero tents, we use doubling in the original
graph metric.

For each $r_j=2^{-j}$, choose a maximal strictly $\frac{r_j}{2}$-separated
net $Z_j$ in $(V,\rho)$ and define
\[
 \psi_{j,z}(x)=\left(1-\frac{\rho(x,z)}{r_j}\right)_+.
\]
Maximality gives a center within distance $\frac{r_j}{2}$ of every vertex.
At any vertex, at most $M=\lceil Q^3\rceil$ of these tents are nonzero.
Indeed, their centers lie in the original ball $B_G(x,Rr_j)$ and
are strictly $\frac{Rr_j}{2}$-separated in the original metric. Three
applications of its doubling condition cover that ball by at most
$Q^3$ balls of radius $\frac{Rr_j}{8}$, each containing at most one center.
This argument includes $j=0$: nonzero tents require $\rho(x,z)<1$.
It makes no assumption on the total number of net points.

Let all coefficients below be independent, with triangular density
\[
 \nu(t)=(1-|t|)_+,
 \qquad \int_{\mathbb R}\nu(t)\,dt=1,
 \qquad \|\nu\|_\infty=1,
 \qquad \|\nu'\|_{L^1}=2.
\]
Set $\alpha=\frac{\beta+p}{2p}$. The inequality $\alpha>1$
makes the per-scale Lipschitz bounds summable, and $\alpha p<\beta$
allows the density moment estimates in
Lemma~\ref{const:lem:explicit-occupation}. For $a\in\{0,1\}$
and $1\le k\le p$, define
\[
 f_k^{(a)}(x)=\sum_{j\ge0}r_j^\alpha
          \sum_{z\in Z_j}\xi_{j,z,k}^{(a)}\psi_{j,z}(x),
 \qquad
 F^{(a)}=(f_1^{(a)},\ldots,f_p^{(a)}),\qquad
 F=F^{(0)}+F^{(1)}.
\]

Bounded overlap gives a Lipschitz estimate for each realization.
For the density estimates, we also need a tent that is nonzero
at $x$ and vanishes on a specified set of samples, so its
coefficient affects the value at $x$ independently. Put
$\tau=2^{1-\alpha}$ and $B=1+\frac{6M}{1-\tau}$ for the
geometric-series bound.
\begin{lemma}
\label{const:lem:explicit-gaussian}
Every realization satisfies
\[
 \|F\|_\infty+\operatorname{Lip}_\rho F\le B.
\]
For any vertex $x$ and nonempty finite set $S$ with
$\delta=\rho(x,S)>0$, each scalar half-field has a coefficient
absent from all values on $S$ whose amplitude at $x$ is at least
$\frac{\delta^\alpha}{2\cdot8^\alpha}$. For $S=\emptyset$, there is such
a coefficient with amplitude at least $\frac{1}{2}$.
\end{lemma}
\begin{proof}
The coefficients have absolute value at most one, so the
range norm of one scalar layer is at most $Mr_j^\alpha$.
For its Lipschitz bound, only tents nonzero at either of the
two vertices can contribute. This gives $2Mr_j^{\alpha-1}$.
The layers are summable in the Lipschitz norm, and the
coordinatewise estimates give
\[
 \|F\|_\infty\le\frac{2M}{1-2^{-\alpha}},\qquad
 \operatorname{Lip}_\rho F\le\frac{4M}{1-\tau}.
\]
Their sum is at most $\frac{6M}{1-\tau}<B$. The same bound
holds for all coordinates and all net centers.

For $\delta>0$, choose a dyadic scale with
$\frac{\delta}{8}\le r_j\le\frac{\delta}{4}$ and a center $z$ with
$\rho(x,z)\le \frac{r_j}{2}$. Then $\psi_{j,z}(x)\ge\frac{1}{2}$, whereas for
$y\in S$,
\[
 \rho(y,z)\ge\delta-\frac{r_j}{2}>r_j.
\]
Thus this coefficient affects no observation on $S$, and its
amplitude at $x$ is at least $\frac{r_j^\alpha}{2}\ge
\frac{\delta^\alpha}{2\cdot8^\alpha}$. With $S=\emptyset$, take $j=0$
and a center within distance $\frac{1}{2}$ of $x$.
\end{proof}

For joint densities in the first half-field, we isolate a
coefficient from the earlier samples in a fixed order. For
mixed differences in the second half-field, we isolate it
from all other samples. Let $q\ge2$ be an integer and let
$0<\gamma\le1$. Take a tuple $(x_1,\ldots,x_q)$, allowing
repetitions, and write the two distances as
\[
 r_i=\min_{j<i}\rho(x_i,x_j)\quad(2\le i\le q),\qquad
 \widehat r_i=\min_{j\ne i}\rho(x_i,x_j)\quad(1\le i\le q).
\]
Let $\eta_i^{(0)},\eta_i^{(1)}$ be independent standard Gaussian
vectors in $\mathbb R^p$, independent of the fields and of one
another. For $\varepsilon>0$, write
\[
 X_i=F^{(0)}(x_i)+\frac{\varepsilon}{\sqrt2}\eta_i^{(0)},
 \qquad
 Y_i=F^{(1)}(x_i)+\frac{\varepsilon}{\sqrt2}\eta_i^{(1)}.
\]
The two observation vectors $X=(X_i)_{i=1}^q$ and
$Y=(Y_i)_{i=1}^q$ are independent. Write $p_X,p_Y$ for their
densities on $(\mathbb R^p)^q$. For a function on that space,
write $\Delta_h^{(i)}f(y_1,\ldots,y_q)
=f(y_1,\ldots,y_i+h,\ldots,y_q)-f(y_1,\ldots,y_q)$ for a difference in
block $i$, with $h\in\mathbb R^p$.
With $H=4\cdot8^\alpha$, we have
\begin{equation}\label{const:eq:bounded-density}
 \|p_X\|_\infty\le H^{pq}
       \prod_{i=2}^q(\varepsilon^2+r_i^{2\alpha})^{-\frac{p}{2}},
\end{equation}
and
\begin{equation}\label{const:eq:bounded-mixed-difference}
 \left\|\prod_{i=1}^q\Delta_{h_i}^{(i)}p_Y\right\|_{L^1}
 \le(2pH^\gamma)^q\prod_{i=1}^q
       \|h_i\|_2^\gamma
       (\varepsilon^2+\widehat r_i^{2\alpha})^{-\frac{\gamma}{2}}.
\end{equation}
All constants are uniform in the tuple, including coincident samples.

For \eqref{const:eq:bounded-density}, select a coarse coefficient
at $x_1$ of amplitude at least $\frac12$ in each target
coordinate. For $i\ge2$, when $r_i^\alpha\ge\varepsilon$,
Lemma~\ref{const:lem:explicit-gaussian} with
$S=\{x_1,\ldots,x_{i-1}\}$ gives a coefficient at $x_i$
of amplitude at least $\frac{r_i^\alpha}{2\cdot8^\alpha}$
that vanishes on earlier samples. When
$r_i^\alpha<\varepsilon$, select the independent noise at
sample $i$ instead. The field coefficients are distinct
because each later one vanishes where any earlier one
was selected. The noise variables have separate sample
indices even at coincident vertices.

Condition on the unselected variables. In each target
coordinate, columns correspond to selected variables and rows
to observations, both indexed in sample order. Column $i$ vanishes
in rows $j<i$ by the choice of variables, and its diagonal entry is
the amplitude at sample $i$. Thus this map is lower triangular. A selected triangular-density
variable has density norm one before scaling, and the
standard Gaussian density has norm at most one. The first
scaled density thus has norm at most two. At every other
sample the scaled density norm is at most
\[
 H(\varepsilon^2+r_i^{2\alpha})^{-\frac{1}{2}}.
\]
For a field coefficient use $\varepsilon\le r_i^\alpha$
and $H\ge2\sqrt2\,8^\alpha$. For a noise variable use its
amplitude $\frac{\varepsilon}{\sqrt2}$ and
$r_i^\alpha<\varepsilon$. The triangular change of variables
multiplies the scaled density bounds over samples and
coordinates. Averaging over the unselected variables
preserves the bound. The countable series causes no change
to the conditioning because the unselected remainder
converges in the Lipschitz norm and is independent of the
finitely many selected terms.

For \eqref{const:eq:bounded-mixed-difference}, select a
coefficient in the second half-field at $x_i$ vanishing on
all other samples if $\widehat r_i^\alpha\ge\varepsilon$.
Otherwise select its independent Gaussian noise. The
selected variables affect only their own blocks, so their
joint density is a product $\prod_i k_i$. Convolving with
the law of the independent remainder gives $p_Y$.
For a product of $p$ triangular densities of scale $s$,
translation and the weak derivative bound on $\nu$ give
\[
 \|\Delta_h k_i\|_{L^1}
 \le\min\{2,\frac{2p\|h\|_2}{s}\}
 \le2p\|h\|_2^\gamma s^{-\gamma}.
\]
The same bound holds for the product Gaussian density at its own
scale, since a standard Gaussian density has derivative of
$L^1$ norm $\sqrt{\frac{2}{\pi}}<2$. The selected scale is at least
$\frac{\widehat r_i^\alpha}{2\cdot8^\alpha}$ in the field case and is
$\frac{\varepsilon}{\sqrt2}$ in the noise case. In either case the bound is
\[
 \|\Delta_h k_i\|_{L^1}
 \le2pH^\gamma\|h\|_2^\gamma
       (\varepsilon^2+\widehat r_i^{2\alpha})^{-\frac{\gamma}{2}}.
\]
The mixed difference of the product factors block by block.
Convolution with the remainder contracts the $L^1$ norm,
giving \eqref{const:eq:bounded-mixed-difference}.

The sum $X+Y$ has the law of
$(F(x_i)+\varepsilon\eta_i)_{i=1}^q$ with independent standard
Gaussian $\eta_i$. With $g_\varepsilon$ the Gaussian density of
covariance $\varepsilon^2 I_p$, conditioning on $F$ gives
\[
 (p_X*p_Y)(y_1,\ldots,y_q)
   =\mathbb E\prod_{i=1}^q g_\varepsilon(y_i-F(x_i)).
\]
Young's inequality bounds the mixed differences of this convolution
in $L^\infty$ by the product of the right sides of
\eqref{const:eq:bounded-density} and
\eqref{const:eq:bounded-mixed-difference}.

Conditional on the field $F$, a uniformly sampled vertex $x$
and independent Gaussian noise of variance $\varepsilon^2$ in
each coordinate give a smoothed observation with density
$\mathcal L_\varepsilon$. A point moment over $F$ bounds this
density at each grid point. An increment moment links the bounds
on successive grids. For $\varepsilon>0$, define
\[
 g_\varepsilon(w)=(2\pi\varepsilon^2)^{-\frac{p}{2}}
        \exp\left(-\frac{\|w\|_2^2}{2\varepsilon^2}\right),
 \qquad
 \mathcal L_\varepsilon(y)=\int_Vg_\varepsilon(y-F(x))\,d\mu(x).
\]
For every realization, $\mathcal L_\varepsilon$ is nonnegative and
smooth. All estimates in the next lemma are uniform for
$\ell\le\varepsilon\le1$.

Choose conjugate H\"older exponents for the two factors of the
convolution estimate,
\[
 a=\frac{\beta+\alpha p}{2\alpha p},\qquad
 a'=\frac{a}{a-1}.
\]
To make the kernel integrals and the dyadic sum converge, take
\[
 \gamma=\min\left\{1,\frac{\beta}{4\alpha a'}\right\},\qquad
 q=2\left\lceil\frac{p}{2\gamma}\right\rceil+2.
\]
Then $a>1$, $q$ is even, and
\[
 q\gamma>p,\qquad
 \alpha pa<\beta,\qquad 2\alpha\gamma a'\le\frac{\beta}{2}<\beta.
\]
\begin{lemma}
\label{const:lem:explicit-occupation}
There are $P,I,T>0$, depending only on $(Q,C_b,\beta,p)$, such that
\[
 \|\mathcal L_\varepsilon(y)\|_{L^q}\le P,\qquad
 \|\mathcal L_\varepsilon(y)-\mathcal L_\varepsilon(z)\|_{L^q}
       \le I\|y-z\|_2^\gamma.
\]
Moreover,
\[
 \left\|\sup_{y\in[-2B,2B]^p}\mathcal L_\varepsilon(y)\right\|_{L^q}
       \le4^{-\frac{1}{q}}T.
\]
\end{lemma}
\begin{proof}
For the kernel estimates, use $z>0$ as a scalar exponent and put
\[
 k_{\varepsilon,z}(r)=(\varepsilon^2+r^{2\alpha})^{-\frac{z}{2}},
 \qquad K_{\varepsilon,z}(x,y)=k_{\varepsilon,z}(\rho(x,y)).
\]
In the following integral estimates, $r_0=\varepsilon^{\frac{1}{\alpha}}$
is the smoothing radius, which is at least $\ell$. Inside
$B_\rho(x,r_0)$, \eqref{const:eq:upper-normalized-mass} bounds
its integral by
$C_b2^\beta\varepsilon^{\frac{\beta}{\alpha}-z}\le C_b2^\beta$.
Outside, the dyadic shells $2^{-j-1}<\rho(x,y)\le2^{-j}$
include the points at distance one. Each shell that meets
the complement has $2^{-j}>r_0\ge\ell$ and contributes at
most $C_b2^{\beta+\alpha z}2^{-j(\beta-\alpha z)}$.
Summing with $0<\alpha z<\beta$ gives
\[
 \sup_x\int K_{\varepsilon,z}(x,y)\,d\mu(y)
 \le C_b2^\beta
       \left[1+\frac{2^{\alpha z}}{1-2^{\alpha z-\beta}}\right]
 =:J(z).
\]
For the factors from the first half-field, $r_i$ is the
distance to an earlier sample. Monotonicity gives
\[
 k_{\varepsilon,z}(r_i)
       \le\sum_{j<i}K_{\varepsilon,z}(x_i,x_j).
\]
At each stage the last remaining sample appears only in its
own factor. Integrating in order $x_q,\ldots,x_2$ gives
\[
 \int_{V^q}\prod_{i=2}^q k_{\varepsilon,z}(r_i)\,d\mu^q
       \le(q-1)!J(z)^{q-1}.
\]
For the factors from the second half-field, the analogous
sum runs over all $j\ne i$. The $(q-1)^q$ product terms
are indexed by directed graphs of maps
$\omega:\{1,\ldots,q\}\to\{1,\ldots,q\}$ with $\omega(i)\ne i$.
Each component contains one directed cycle with attached
trees. Integrate the tree leaves first, using one factor $J(z)$ per
edge. For a cycle of length $m\ge2$, let $A_i$ denote the kernel
factor of its $i$th edge and use
\[
 \prod_{i=1}^m A_i\le\frac1m\sum_{j=1}^m
                 \prod_{i\ne j}A_i^{\frac{m}{m-1}}.
\]
In each term, deleting one edge leaves a path whose factors have
exponent $\frac{mz}{m-1}\le2z$. Successive integration from the
path endpoints uses the same one-edge bound. We use that $J$ is
increasing and at least one. When
$2\alpha z<\beta$, this gives
\[
 \int_{V^q}\prod_{i=1}^q
       k_{\varepsilon,z}(\widehat r_i)\,d\mu^q
       \le(q-1)^qJ(2z)^q.
\]
Both estimates include coincident sample points.

For the point moment, evaluate the density of $X+Y$ at
$(y,\ldots,y)$. This equals the expectation of
$\prod_i g_\varepsilon(y-F(x_i))$ for the fixed sample
tuple. The density is bounded by $\|p_X\|_\infty$ since
$p_Y$ is a probability density. Integrating
\eqref{const:eq:bounded-density} with the sequential
kernel estimate gives
\[
 \mathbb E\mathcal L_\varepsilon(y)^q
       \le H^{pq}(q-1)!J(p)^{q-1}.
\]
Taking a $q$th root and using $(q-1)!\le q^{q-1}$ and $J(p)\ge1$
gives the point bound with $P=qH^pJ(p)$.

For the increment take $w=y-z$. Since $q$ is even, the
$q$th absolute moment equals the $q$th moment. In the product
over a sample tuple, block $i$ contributes
$g_\varepsilon(y-F(x_i))-g_\varepsilon(z-F(x_i))$.
Using the joint density identity, the expected product is
$\prod_i\Delta_w^{(i)}p_{X+Y}$ evaluated at $(z,\ldots,z)$.
Applying the convolution bound gives
\[
\begin{aligned}
 &\mathbb E|\mathcal L_\varepsilon(y)-\mathcal L_\varepsilon(z)|^q\\
 &\quad\le(2pH^{p+\gamma})^q\|y-z\|_2^{q\gamma}
   \int_{V^q}\left[\prod_{i=2}^q k_{\varepsilon,p}(r_i)\right]
              \left[\prod_{i=1}^q
                  k_{\varepsilon,\gamma}(\widehat r_i)\right]d\mu^q.
\end{aligned}
\]
The vertex sums are finite, and positive Gaussian smoothing
ensures all densities and differences are defined. Apply
H\"older with $(a,a')$ so the sequential and nearest-neighbor
kernel estimates can be used separately. The integral is
at most
\[
 \bigl[(q-1)!J(pa)^{q-1}\bigr]^{\frac{1}{a}}
 \bigl[(q-1)^qJ(2\gamma a')^q\bigr]^{\frac{1}{a'}}.
\]
Both kernel estimates apply by the parameter inequalities.
After taking the $q$th root, the combinatorial factors
give at most $q^{\frac1a}q^{\frac1{a'}}=q$. The remaining
factors are at most
$J(pa)^{\frac1a}J(2\gamma a')^{\frac1{a'}}$. Thus the
increment estimate holds with
\[
 I=2pqH^{p+\gamma}
        J(pa)^{\frac{1}{a}}J(2\gamma a')^{\frac{1}{a'}}.
\]

To pass from these moments to the supremum, take nested
dyadic grids in $[-2B,2B]^p$ of mesh $4B2^{-j}$. The
initial grid has $2^p$ points. At step $j\ge1$ there are
at most $2^{p(j+1)}$ points, each with a parent on the
preceding grid within Euclidean distance
$4B\sqrt p\,2^{-j}$. Bounding the moment of the maximum
by the sum of the increment moments gives the following
$L^q$ bound for the largest parent--child increment.
\[
 2^{\frac{p}{q}}I(4B\sqrt p)^\gamma 2^{-j(\gamma-\frac{p}{q})}.
\]
The initial maximum has $L^q$ norm at most $2^{\frac{p}{q}}P$.
Following the parents of any grid point back to the initial
grid expresses its value as an initial value plus the increments
along that chain. Thus each finite-grid maximum is bounded by the
initial maximum and the sum of the largest increments. Applying
Minkowski's inequality and using $\gamma>\frac{p}{q}$ gives the
supremum bound with
\[
 T=2^{\frac{p+2}{q}}\left[
      P+\frac{I(4B\sqrt p)^\gamma}{2^{\gamma-\frac{p}{q}}-1}\right].
\]
Continuity and density of the union of the grids justify passage
from finite-grid maxima to the full supremum.
\end{proof}

The edge Lipschitz estimate sets the rounding scale. At that same
scale the supremum estimate selects one field whose occupation
bound holds at every rounding cell. Evaluating at a cell center
gives a lower bound on the Gaussian contribution of each vertex
in the cell, yielding the fiber constant
\[
 \Gamma_p=B^p\max\{1,(2\pi)^{\frac{p}{2}}e^{\frac{p}{8}}T\},
\]
which depends only on $(Q,C_b,\beta,p)$.
\begin{lemma}
\label{const:lem:quantified-map}
Every finite graph with $n$ vertices satisfying the stated
metric-doubling and upper-ball hypotheses admits a map
$\phi:V\to\mathbb Z^p$ such that
\[
 \|\phi(x)-\phi(y)\|_\infty\le1\qquad(\{x,y\}\in E),
 \qquad
 \max_z|\phi^{-1}(z)|\le\Gamma_p n^{1-\frac{p}{\beta}}.
\]
\end{lemma}
\begin{proof}
First suppose $R\ge B$, and fix $\varepsilon=\frac{B}{R}\in[\ell,1]$
before choosing the field. The occupation lemma and Markov's
inequality give
\[
 \Pr\left\{\sup_{y\in[-2B,2B]^p}\mathcal L_\varepsilon(y)\le T\right\}
       \ge\frac34.
\]
Choose one realization in this event. Its range and
Lipschitz bounds hold for every realization by
Lemma~\ref{const:lem:explicit-gaussian}. Set
\[
 \phi(x)=\left\lfloor\frac{F(x)}{\varepsilon}\right\rfloor
\]
coordinatewise. Across an edge the field changes by at most
$\frac{B}{R}=\varepsilon$ in $\ell_\infty$ norm. Thus
the floors differ by at most one. For a nonempty fiber over $z$,
the rounding cell has center
\[
 y_z=\varepsilon\left(z+\tfrac12(1,\ldots,1)\right).
\]
A field value in this cell has all coordinates of magnitude at
most $B$. Its coordinates differ from the center by at most
$\frac{\varepsilon}{2}$, so $y_z\in[-2B,2B]^p$. Every vertex of
the fiber satisfies
$\|F(x)-y_z\|_2\le\sqrt p\,\frac{\varepsilon}{2}$ and hence contributes at
least
\[
 (2\pi)^{-\frac{p}{2}}e^{-\frac{p}{8}}\frac{\varepsilon^{-p}}{n}
\]
to $\mathcal L_\varepsilon(y_z)$. Therefore
\[
 |\phi^{-1}(z)|\le(2\pi)^{\frac{p}{2}}e^{\frac{p}{8}}TB^p\frac{n}{R^p}
       \le\Gamma_p n^{1-\frac{p}{\beta}}.
\]
If $R<B$, use a constant map. Its largest fiber has size
$n=R^p n^{1-\frac{p}{\beta}}\le B^p n^{1-\frac{p}{\beta}}
\le\Gamma_p n^{1-\frac{p}{\beta}}$. This also covers the single-vertex
case.
\end{proof}

Lemma~\ref{const:lem:quantified-map} bounds the number of qubits over
each lattice point. We partition the lattice so that pieces
of one color remain separated after buffering, and
pull their neighborhoods back using that bound. In
the cleaning and commutator argument, each buffer
removes its color from the support of the next
commutator~\cite[proof of Theorem~1]{BravyiKoenig}.

\begin{lemma}
\label{const:lem:buffered-lattice}
For integers $p\ge1$ and $b\ge1$, put
\[
 M_p(b)=\bigl[16p(p+1)(b+1)+2b+1\bigr]^p.
\]
There is a partition of $\mathbb Z^p$ into $p+1$ colors of pieces such
that distinct pieces of one color have $\ell_\infty$ distance at
least $2b+2$, and every piece has at most $M_p(b)$ lattice points in
its closed $b$-neighborhood.
\end{lemma}
\begin{proof}
Triangulate the unit cubes by the periodic Kuhn
triangulation and take the barycentric subdivision.
We use the Lipschitz constants of the nodal coordinates
to separate the cells. Up to a coordinate permutation
and translation, the original coordinates are $1-x_1$,
$x_1-x_2$, $\ldots$, $x_{p-1}-x_p$, and $x_p$.
Their $\ell_\infty$ Lipschitz constants are at most two.
Order the original vertices $v_1,\ldots,v_{p+1}$ along the face
flag of a subdivision simplex, so face $j$ has vertices
$v_1,\ldots,v_j$. Let $\lambda_j$ be the coordinate of its
barycenter and $\mu_i$ the original coordinate of $v_i$. Each
barycenter gives weight $\frac{1}{j}$ to every vertex of its face.
Thus $\mu_i=\sum_{j\ge i}\frac{\lambda_j}{j}$ and
$\lambda_j=j(\mu_j-\mu_{j+1})$ for $\mu_{p+2}=0$.
For $j\le p$ this has Lipschitz constant at most $4j$.
For $j=p+1$ the bound is $2(p+1)\le4p$. Continuity across simplex
faces gives the same global bound for each nodal coordinate.

Scale the triangulation by $a_0=8p(p+1)(b+1)$ and color subdivision
vertices by the dimension of the corresponding original face.
Each simplex has distinct vertex colors. Assign every point of
$\mathbb R^p$ to a maximizing nodal coordinate, resolving ties by a
fixed ordering. At most $p+1$ nodal coordinates are positive at a
point and they sum to one, so the assigned coordinate is at least
$\frac{1}{p+1}$.
At a point assigned to a distinct vertex of the same color, the first
coordinate is zero. The assigned cells of one color are therefore
separated by at least
\[
 \frac{a_0}{4p(p+1)}=2b+2.
\]
The closed star of a subdivision vertex lies in the $\ell_\infty$
ball of radius $a_0$ about that vertex: every original simplex
containing its original face lies in a cube of side $a_0$ containing
that vertex. Each assigned cell's closed $b$-neighborhood thus lies
in a cube of side $2a_0+2b$, containing at most
$(2a_0+2b+1)^p=M_p(b)$ integer points. Intersecting the cells with
$\mathbb Z^p$ proves the assertion.
\end{proof}

For the code argument, let $\mathsf S$ be the stabilizer
group with its specified generating list, let $\mathcal C$
be the codespace, and let $\Pi$ be its projector. Every
listed generator has clique support in the check
connectivity graph. For a region $A$, write $A^c=V\setminus A$
and $N_r(A)=\{x:\dist(x,A)\le r\}$, with
$N_r(\varnothing)=\varnothing$. A Pauli with scalar
logical action is called trivial, including a scalar
multiple of a stabilizer.

\begin{lemma}
\label{const:lem:pauli-correctability}
A region $A$ is correctable if and only if every normalizer Pauli
supported in $A$ acts as a scalar on $\mathcal C$. Consequently, regions
of cardinality less than $d$ and subsets of correctable regions are
correctable. Every codespace-preserving operator supported in a
correctable region acts as a scalar on $\mathcal C$.
\end{lemma}
\begin{proof}
For erasure of $A$, the Knill--Laflamme condition
\cite[Theorem~3.2]{KnillLaflamme} takes the form
\[
 \Pi O_A\Pi=c_{O_A}\Pi
 \quad\hbox{for every operator }O_A\hbox{ supported in }A.
\]
For completeness, this finite-dimensional erasure criterion can be
seen directly. In an orthonormal code basis $\{\psi_i\}$ it is
equivalent to
\[
 \operatorname{Tr}_{A^c}|\psi_i\rangle\langle\psi_j|
       =\delta_{ij}\rho_A
\]
for one density matrix $\rho_A$. Diagonalize
$\rho_A=\sum_\alpha\lambda_\alpha
|\alpha\rangle\langle\alpha|$, retaining its positive eigenvalues.
Then
\[
 |\psi_i\rangle
 =\sum_\alpha\sqrt{\lambda_\alpha}
   |\alpha\rangle_A|\eta_{\alpha i}\rangle_{A^c},\qquad
 \langle\eta_{\alpha i},\eta_{\beta j}\rangle
 =\delta_{\alpha\beta}\delta_{ij}.
\]
An isometry on the surviving subsystem sending
$\eta_{\alpha i}$ to $|\alpha\rangle_E|i\rangle$ recovers the
logical state, proving sufficiency. Conversely, a Stinespring
isometry for exact recovery must send every encoded pure state to
that recovered pure state tensored with an environment vector.
Linearity applied to superpositions makes the environment vector
independent of the logical state. The erased subsystem is part of
this environment, yielding the displayed partial-trace identity.

Expand $O_A$ in the Pauli basis. If a Pauli $P$ anticommutes with a
stabilizer $g$, then
$\Pi P\Pi=\Pi gPg\Pi=-\Pi P\Pi=0$.
Every other Pauli is a normalizer Pauli and preserves the codespace.
This proves the stated criterion. The distance definition and
inclusion of regional operator algebras give the first two
consequences. Finally, if $O_A$ preserves the codespace, then
$O_A\Pi=\Pi O_A\Pi=c_{O_A}\Pi$.

We will also use that a scalar normalizer Pauli is a stabilizer modulo
phase. Indeed,
$\Pi=|\mathsf S|^{-1}\sum_{g\in\mathsf S}g$.
If $P|_{\mathcal C}=\lambda I$ with $P$ a normalizer Pauli, then
$\operatorname{Tr}(\Pi P)=\lambda\dim\mathcal C\ne0$.
Pauli trace orthogonality implies that some $gP$ is scalar, as claimed.
\end{proof}

\begin{lemma}
\label{const:lem:cleaning}
If $A$ is correctable, every logical Pauli has a physical Pauli
representative supported in $A^c$.
\end{lemma}
\begin{proof}
Modulo phases, the physical Pauli space is the nondegenerate
symplectic vector space $\F_2^{2n}$, with the symplectic form recording
commutation. Let $P$ be a normalizer Pauli. If its restriction $P_A$
did not belong to the space of restrictions of stabilizers, a linear
functional vanishing on that restriction space and nonzero on $P_A$
would exist. By nondegeneracy of the symplectic form on the Pauli
space of $A$, this functional is commutation with a Pauli $Q$
supported in $A$. Thus $Q$ commutes with every stabilizer and
anticommutes with $P$. Correctability and
Lemma~\ref{const:lem:pauli-correctability} imply that $Q$ is a
stabilizer modulo phase, contradicting the fact that $P$ normalizes
$\mathsf S$. Hence some stabilizer has the same restriction to $A$
as $P$, and multiplication by that stabilizer cancels this restriction
without changing the logical action.
\end{proof}

\begin{lemma}
\label{const:lem:separated-union}
Let $A_1,\ldots,A_t$ be disjoint correctable regions. If no listed
stabilizer generator intersects two distinct regions, their union is
correctable. In particular, pairwise graph distance greater than one
is sufficient.
\end{lemma}
\begin{proof}
A normalizer Pauli supported in the union factors as
$P=\prod_iP_i$, with $P_i$ supported in $A_i$. Each
listed generator intersects at most one factor support.
Commutation with $P$ therefore makes every $P_i$ a
normalizer Pauli. Correctability of each $A_i$ makes
its logical action scalar, and so $P$ also acts as a
scalar. Apply Lemma~\ref{const:lem:pauli-correctability}.
The graph-distance condition ensures that no generator
hits two regions because each generator support is a
clique.
\end{proof}

For a physical unitary $F$ of finite spread, write
$\spr(F)$ for its least nonnegative integer spread bound. This is the
smallest $r$ for which conjugation by the unitary and by its inverse
sends operators supported in $A$ into the algebra on $N_r(A)$.
A spread bound can be rounded up. Composing the support
inclusions gives
\[
 \spr(FG)\le\spr(F)+\spr(G),\qquad
 \spr(F^\dagger)=\spr(F).
\]
Physical Pauli operators have spread zero.
For logical unitaries, set
$\mathrm{CH}_0=\{e^{i\theta}I\}$ and
$\mathrm{CH}_1=U(1)\cdot\mathrm{Pauli}$, and recursively define
\[
 \mathrm{CH}_{r+1}
 =\{F:\ FPF^\dagger\in\mathrm{CH}_r
          \text{ for every logical Pauli }P\}.
\]
Here $F$ is unitary, and all levels include global phases. Write
$[F,P]=FPF^\dagger P^\dagger$ for the group commutator.

\begin{lemma}
\label{const:lem:nested-hierarchy}
For $q\ge1$, a unitary $F$ belongs to $\mathrm{CH}_q$ if and only if
every $q$-fold nested group commutator with Pauli operators is scalar.
\end{lemma}
\begin{proof}
Every positive hierarchy level is invariant under right multiplication
by a Pauli. This is immediate for the first level. For $r\ge2$, if
$F\in\mathrm{CH}_r$ and $Q$ is Pauli, then
\[
 (FQ)P(FQ)^\dagger
 =F(QPQ^\dagger)F^\dagger
 =\pm FPF^\dagger\in\mathrm{CH}_{r-1}.
\]
Multiplying by $Q^\dagger$ proves the converse.
For the base case of the claimed characterization, scalar
commutators mean that conjugation by $F$ sends every Hermitian Pauli
generator to itself up to a sign. A Pauli $Q$ realizes the same signs
on the standard $X$ and $Z$ generators. Thus $Q^\dagger F$ commutes
with the full matrix algebra and is scalar; hence
$F\in\mathrm{CH}_1$. Conversely, commutators of Paulis are scalar.
For $q\ge2$, right-Pauli invariance gives
\[
 F\in\mathrm{CH}_q
 \quad\Longleftrightarrow\quad
 [F,P]\in\mathrm{CH}_{q-1}\quad\hbox{for every Pauli }P.
\]
Induction completes the proof.
\end{proof}

\begin{lemma}
\label{const:lem:commutator-support}
If a physical unitary $F$ is supported in $S$ and has symmetric
spread at most $r$, then for every physical Pauli $P$,
\[
 \supp([F,P])\subseteq S\cap N_r(\supp(P)).
\]
\end{lemma}
\begin{proof}
Factor $P=P_SP_{S^c}$. The second factor commutes with $F$, so
$[F,P]=FP_SF^\dagger P_S^\dagger$ is supported in $S$.
The spread bound places $FP_SF^\dagger$ in
$N_r(\supp(P_S))$, which also contains $\supp(P_S)$.
Thus the product is supported in this neighborhood, and hence in
$N_r(\supp(P))$ as well.
\end{proof}

At step $j$ of the following argument, the buffer must
cover the spread of the preceding commutator. Cleaning
each Pauli away from its buffered color leaves the last
commutator supported in $Q_0$, which is correctable.
\begin{lemma}
\label{const:lem:buffered-hierarchy}
Let $q\ge1$ and $\sigma_0\ge1$ be integers. Suppose
\[
 V=Q_0\sqcup Q_1\sqcup\cdots\sqcup Q_q,
\]
where $Q_0$ and every $N_{2^{j-1}\sigma_0}(Q_j)$, $1\le j\le q$,
are correctable. A codespace-preserving unitary of spread
at most $\sigma_0$ has logical action in $\mathrm{CH}_q$.
\end{lemma}
\begin{proof}
Choose arbitrary logical Paulis
$\overline P_1,\ldots,\overline P_q$. Clean the $j$th
Pauli off the buffer for its assigned color.
Lemma~\ref{const:lem:cleaning} gives representatives with
\[
 \supp(P_j)\cap N_{2^{j-1}\sigma_0}(Q_j)=\varnothing.
\]
Set $K_0=U$ and $K_j=[K_{j-1},P_j]$. All these unitaries
preserve the codespace. Subadditivity and zero Pauli
spread give $\spr(K_{j-1})\le2^{j-1}\sigma_0$, so
Lemma~\ref{const:lem:commutator-support} gives
\[
 \supp(K_j)\subseteq\supp(K_{j-1})
                      \cap N_{2^{j-1}\sigma_0}(\supp(P_j)).
\]
The first factor keeps the support exclusions from earlier
steps. The second excludes $Q_j$ by the cleaning choice
and symmetry of graph distance. Inductively,
\[
 \supp(K_j)\subseteq V\setminus\bigcup_{i=1}^jQ_i.
\]
Hence $K_q$ is supported in $Q_0$. Its logical action is scalar by
Lemma~\ref{const:lem:pauli-correctability}. Since the logical Paulis
were arbitrary, Lemma~\ref{const:lem:nested-hierarchy} gives the result.
\end{proof}

\begin{proposition}
\label{const:prop:distance}
Suppose the hypotheses of the gate-dependent bound in
Theorem~\ref{thm:capacity}(2) hold, with a common upper bound
$\sigma$ on the spread of the implementing unitaries.
Set
\[
 p=h-1,\qquad
 \sigma_0=\max\{1,\lceil\sigma\rceil\},\qquad b=2^{p-1}\sigma_0.
\]
Then
\[
 d\le\Gamma_p M_p(b)n^{1-\frac p\beta},
\]
and one may take
\[
 K_{\mathrm{II}}=[\Gamma_pM_p(b)]^{\frac{\beta}{\beta+1-h}},
 \qquad d^{\frac{\beta}{\beta+1-h}}\le K_{\mathrm{II}}n.
\]
\end{proposition}
\begin{proof}
Pull back the lattice pieces of
Lemma~\ref{const:lem:buffered-lattice} under the map in
Lemma~\ref{const:lem:quantified-map}, and let
$Q_0,\ldots,Q_p$ be their color unions. The edge bound
makes $\phi$ globally $1$-Lipschitz within each connected
component. The $b$-neighborhood of a pulled-back piece
therefore maps into the lattice $b$-neighborhood of the
corresponding target piece. This image occupies at most $M_p(b)$
lattice sites, so the graph neighborhood contains at most
\[
 \Gamma_pM_p(b)n^{1-\frac p\beta}.
\]
The edge Lipschitz bound also gives graph distance at least $2b+2$
between distinct pieces of one color. Their $b$-neighborhoods have
distance at least two. If $d$ exceeded the displayed size bound,
each neighborhood would be correctable by
Lemma~\ref{const:lem:pauli-correctability}. The union of these
neighborhoods is $N_b(Q_j)$, which is correctable by
Lemma~\ref{const:lem:separated-union}. For $j=0$ this gives
correctability of $Q_0$. For $1\le j\le p$ it gives correctability
of $N_{2^{j-1}\sigma_0}(Q_j)$ because $2^{j-1}\sigma_0\le b$.
Lemma~\ref{const:lem:buffered-hierarchy} would therefore force
$\overline U\in\mathrm{CH}_p$, contradicting the gate hypothesis.
This proves the first bound. Raising it to
$\frac{\beta}{\beta-p}$ gives the stated endpoint directly, without a
diameter-volume comparison.
\end{proof}

\textbf{Completion of Theorem~\ref{thm:capacity}(2).}
Section~\ref{sec:capacity-separators} proves the general distance bound.
Proposition~\ref{const:prop:distance} gives the gate-dependent bound
\eqref{eq:joint-distance-bound} under the additional gate hypothesis.

The constants $K_{\mathrm I}$ and $K_{\mathrm{dist}}$ depend only on
$(Q,C_b,\beta)$. The fiber and buffer bounds give the additional
$(h,\sigma)$ dependence of $K_{\mathrm{II}}$. The estimates hold at
every finite size satisfying the corresponding hypotheses.
Section~\ref{app:code} constructs families attaining both general exponents.

\section{Construction of saturating CSS codes and stable Hamiltonians}
\label{app:code}\label{sec:code-proof-sketch}
Section~\ref{sec:subdivision} chooses a Tanner seed and determines
the parameters of its square subdivision. Section~\ref{app:graph}
realizes the fractal geometry in the actual check graph while
preserving those parameters, offering the construction of Theorem~\ref{thm:saturation}(1) with $\beta>2$ (The well-known toric code gives the construction with $\beta=2$). Section~\ref{sec:fractal-order} proves a quadratic generation bound
on the two specified check lists and uses it to obtain the stability of the phase, i.e., Theorem~\ref{thm:saturation}(2). 

\subsection{Tanner seeds and square subdivision}
\label{sec:scales}
\label{sec:seed-data}
\label{sec:seed-matrices}
\label{sec:pairing}
\label{sec:subdivision}

The same scale choices must control the seed size and the geometry.
We first match the number of sheets to $L^{\beta-2}$, then choose
Tanner seeds whose compatible quotients label those sheets.
Set $\alpha=\beta-2>0$, fix $p=3$, and choose a positive integer $\ell$ so that
\[
 b=p^{3\ell},\qquad \lambda=b^{\frac{1}{\alpha}}>3.
\]
Let $j_-$ be the largest odd integer at most $\lambda$ and put $j_+=j_-+2$. If $\lambda=j_-$, take $j_i=j_-$ for all $i$. Otherwise set
\[
 t=\frac{\log\lambda-\log j_-}{\log j_+-\log j_-},\qquad
 e_i=\lfloor it\rfloor-\lfloor(i-1)t\rfloor,\qquad j_i=j_-+2e_i.
\]
Thus $j_i\in\{j_-,j_+\}$ and $j_i\ge3$. Define
\[
 J_0=1,\qquad J_i=\prod_{h=1}^i j_h,\qquad L_m=J_m,\qquad M_m=b^m.
\]
Every $L_m$ is odd. With $a_*=\frac{j_-}{j_+}$, the scales obey
\begin{equation}\label{eq:balance}
 a_*\lambda^i\le J_i\le\lambda^i,\qquad M_m=\Theta(L_m^\alpha).
\end{equation}
Indeed, in the nonconstant case,
\[
 \log J_i=i\log j_-+\lfloor it\rfloor\log(\frac{j_+}{j_-}),\qquad
 i\log\lambda-\log(\frac{j_+}{j_-})<\log J_i\le i\log\lambda.
\]
The constant case satisfies the same bounds.

The sheet labels come from a tower of congruence quotients with
exactly the sizes chosen above. Write
\[
 \Gamma(p^u)=\ker\bigl(SL_2(\Z)\to SL_2(\Z/p^u\Z)\bigr),\qquad
 H_m=\Gamma(p)/\Gamma(p^{\ell m+1}),\qquad H_0=\{1\}.
\]
Reduction of $SL_2(\Z)$ modulo $p^u$ is surjective. The kernel of
reduction from level $u+1$ to $u$ consists of matrices $I+p^uM$ with
$\operatorname{tr}(M)=0$ modulo $p$, and has order $p^3$. Grouping
$\ell$ steps gives a normal quotient $H_m\to H_{m-1}$ with kernel
size $b$, so $|H_m|=M_m$.

Golowich and Kaufman \cite[Proposition 10, Corollary 11, Theorems 14--15 and 46]{GK}
supply the required almost-Ramanujan Cayley families and
product-expanding local codes. Our $H_m$ form a subsequence of their
congruence quotients \cite[Section 5.4]{GK}.

The degree must meet the distance and small-set expansion thresholds
for the same local codes. First fix a rational $\rho_*>0$ below the
uniform product-expansion constant supplied by~\cite[Proposition 10 and Corollary 11]{GK}
for code rates in $[\frac{1}{8},\frac{7}{8}]$. Then choose an available
degree $\Delta$ sufficiently large for the local-code existence
result, the distance theorem, and the small-set expansion
theorem~\cite[Theorems 15 and 18]{GK}, with $\rho_*\Delta>2$. This
degree is independent of $m$. Take inverse-closed labeled generator
multisets
\[
 A_m=(a_i)_{i\in I},\qquad B_m=(c_j)_{j\in J},\qquad |I|=|J|=\Delta.
\]
Repeated group elements retain distinct edge labels, as allowed in \cite[Remark 47]{GK}. Fix inverse-pairing involutions
\[
 a_{\iota_A(i)}=a_i^{-1},\qquad c_{\iota_B(j)}=c_j^{-1}.
\]
Put $a=\lfloor\frac{\Delta}{4}\rfloor$ and $c=\Delta-a$. Fix binary codes $C_A,C_B\subseteq\F_2^\Delta$ of dimensions $a,c$ such that both $(C_A,C_B)$ and $(C_A^\perp,C_B^\perp)$ are $\rho_*$-product expanding, for this previous $\rho_*$. For example, the primal condition says that each
\[
 z\in C_A\otimes\F_2^\Delta+\F_2^\Delta\otimes C_B
\]
has a decomposition $z=x+y$ in the two summands with
\[
 \wt(z)\ge\rho_*\Delta\bigl(\#\text{ nonzero columns of }x
                   +\#\text{ nonzero rows of }y\bigr).
\]
The dual pair satisfies the analogous condition. Once $\Delta,\rho_*$
are fixed, the existence theorem permits deterministic finite search
over local subspaces. The degree choice includes Theorem 18
of~\cite{GK} for the energy barrier.
Appendix~\ref{app:energy-barriers} checks the resulting small-set
expansion input in the chosen local bases.

Choose bases consisting of support-minimal nonzero words, denoted
$\mathcal U,\mathcal V$ for $C_A,C_B$ and $\mathcal R,\mathcal Z$ for
their duals. If $w$ is not support minimal, choose
$0\ne u$ with $\supp(u)\subsetneq\supp(w)$. Over $\F_2$, both $u$
and $w+u$ have smaller support. Induction shows that support-minimal
words span the code, and a lexicographic choice makes the bases
deterministic. Use these local codes and bases at every congruence
level $m$.

Place a seed qubit $f(g,i,j)$ on each directed left-right face with corners
\[
 (g,00),\quad(a_i g,10),\quad(gc_j,01),\quad(a_i gc_j,11).
\]
The four part labels keep the vertex sets disjoint even when group elements coincide. Put $X$-checks at parts $00,11$ and $Z$-checks at parts $10,01$, with matrices
\begin{align}
 H_X^0[(00,h,u,v),f(g,i,j)]&=\mathbf1_{h=g}u_iv_j,\label{eq:seedmat}\\
 H_X^0[(11,h,u,v),f(g,i,j)]&=\mathbf1_{h=a_i gc_j}u_{\iota_A(i)}v_{\iota_B(j)},\notag\\
 H_Z^0[(10,h,r,z),f(g,i,j)]&=\mathbf1_{h=a_i g}r_{\iota_A(i)}z_j,\notag\\
 H_Z^0[(01,h,r,z),f(g,i,j)]&=\mathbf1_{h=gc_j}r_i z_{\iota_B(j)}.\notag
\end{align}
Here $u\in\mathcal U$, $v\in\mathcal V$, $r\in\mathcal R$, and $z\in\mathcal Z$. The inverse labels express the edge as viewed from its other endpoint. They align local coordinates without assuming invariance of the local codes under inverse permutations.

Orthogonality holds separately on each labeled shared edge. For rows at $(00,h)$ and $(10,h')$, fix a label $i$ with $a_ih=h'$. Summing their common entries over $j$ gives
\[
 u_i r_{\iota_A(i)}\sum_jv_jz_j=u_i r_{\iota_A(i)}(v\cdot z)=0.
\]
For rows at $(11,h)$ and $(01,h')$, fix $i$ with $a_ih'=h$ and use $g=h'c_j^{-1}$. The contribution is
\[
 u_{\iota_A(i)}r_i\sum_jv_{\iota_B(j)}z_{\iota_B(j)}
 =u_{\iota_A(i)}r_i(v\cdot z)=0.
\]
The two types of shared $B$-edge similarly give a multiple of $u\cdot r=0$. Thus $H_X^0(H_Z^0)^{\mathsf T}=0$. Moreover, every individual labeled-edge intersection has even cardinality.

There are $N=M_m\Delta^2$ qubits and at most $2M_mac$ rows of each type. Consequently
\[
 k_0\ge N-4M_mac=M_m(\Delta-2a)^2\ge \frac{N}{4}.
\]
The distance theorem \cite[Theorem 15]{GK} gives $d_0\ge c_0N$, hence
\begin{equation}\label{eq:seedparameters}
 N=\Theta(M_m),\qquad k_0=\Theta(M_m),\qquad d_0=\Theta(M_m).
\end{equation}
The seed incidence bound uses full support of each local code
and its dual. Applying product expansion to a nonzero
codeword tensored with a unit vector gives local distance greater than
two. Every decomposition has at least one nonzero row or column and
has weight at least $\rho_*\Delta>2$. A missing coordinate in any
local code would therefore contradict the distance of its dual.

Seed weights and degrees are bounded by $D$. Full support supplies a check at each of the four corner types for every qubit, so
\[
 2\le\deg_X(f),\deg_Z(f)\le D.
\]

We use the square subdivision of Li, Lin, Wills, and
Hsieh~\cite{LLWH}. For these Tanner seeds we construct the squares
without dummy faces and prove the parameter estimates directly from
their incidences.

For every $X$-row $x$, $Z$-row $z$, and individually labeled shared
left-right edge, sort the common face qubits and pair them
consecutively. The even cardinality leaves none unpaired. Each pair
gives a Tanner square
\[
 (x,q_{f_1},z,q_{f_2}).
\]
Its identifier includes the two checks, shared-edge label, and pair index. Distinct squares remain abstractly distinct even if their later images overlap.

For fixed actual seed rows $x,z$ containing $q=f(g,i,j)$, the
two group endpoints and the face labels select the common side:
\[
\begin{array}{c|cccc}
 (\operatorname{part}(x),\operatorname{part}(z))
 &(00,10)&(00,01)&(11,10)&(11,01)\\ \hline
 \text{side of the labeled face }q&A_i&B_j&B_j&A_i
\end{array}
\]
Here the row labels include their local-code basis indices.
Repeated group elements with distinct generator labels give
distinct sides. For this row pair and side, the matching uses
$q$ exactly once. Thus each triple $(x,q,z)$ belongs to exactly
one Tanner square.

At a seed check $x$, the link has one vertex for every qubit
in $\supp(x)$ and one edge for each incident Tanner square. To prove
it is connected, consider $x=(00,h,u,v)$, with support
$\supp(u)\times\supp(v)$. Fix $i\in\supp(u)$. Full support of
$C_A^\perp$ gives $r\in\mathcal R$ with $r_{\iota_A(i)}=1$. For
each $z\in\mathcal Z$, the realized check $(10,a_ih,r,z)$ produces
a perfect matching on
\[
 \{i\}\times(\supp(v)\cap\supp(z)).
\]
Their union connects the row. Indeed, a nonempty proper connected
component $W\subsetneq\supp(v)$ would meet each $\supp(z)$ evenly
because no matching edge leaves $W$. Then $\mathbf1_W$ is orthogonal
to $C_B^\perp$ and belongs to $C_B$, contradicting support-minimality
of $v$. The argument applies to any perfect matching and in
particular to the prescribed consecutive pairing.

Using $u$ and $\mathcal R$ in the same way connects each column, so
the row and column connections span the entire product support.
Inverse-label permutations yield the link at part $11$. Exchanging
primal and dual codes gives both $Z$ links. Thus every check link
is connected.

Set $L=L_m$ and replace each Tanner square by an $L\times L$ unit grid with corners
\[
 x=(0,0),\quad q_{f_1}=(L,0),\quad z=(L,L),\quad q_{f_2}=(0,L).
\]
Even--even vertices are $X$-checks, odd--odd vertices are $Z$-checks,
and mixed-parity vertices are data qubits. Since $L$ is odd, this
agrees with the four original corner types. A spoke is a side of a
Tanner square joining a seed check to a seed qubit. We identify
boundary sites with the same spoke ID and coordinate measured from
the same endpoint. Corners are identified by their vertex IDs.
Distinct open square interiors remain disjoint.

Each shared unit boundary edge contributes once to the incidence matrices:
\begin{equation}\label{eq:submat}
 [H_X^{\rm sub}]_{x,q}=\mathbf1_{\text{a unit grid edge joins }x,q},\qquad
 [H_Z^{\rm sub}]_{z,q}=\mathbf1_{\text{a unit grid edge joins }z,q}.
\end{equation}
The edge indicator counts a shared spoke incidence once, regardless
of the number of incident faces. Every seed qubit belongs to a
paired square: choose incident checks of opposite types and use
the matching on their common labeled side. Each square contains
two seed qubits and the seed incidence bounds give $\Theta(N)$
squares. Their disjoint interiors contribute $\Theta(L^2)$ data
sites per square. Counting the boundary sites as well gives
$n=\Theta(NL^2)$.

The incidences in \eqref{eq:submat} give a CSS code. For a pair of
subdivided checks of opposite types, each common data neighbor lies
on a unique alternating unit square containing both check edges.
An interior data site determines its Tanner square. At an interior
spoke site, one check edge follows the spoke and the other selects
an incident Tanner square. At an original data site $q$, the two
edges specify the original spokes from $q$ to $x$ and $z$, and the
triple $(x,q,z)$ determines the Tanner square. In every case the
other data corner pairs the common neighbors, so the overlap is even.

For the $X$ sector, place the even--even checks of each Tanner square
on an $s_L\times s_L$ coefficient grid with $s_L=\frac{L+1}{2}$.
Grid edges run through the intervening data sites. Gluing these
grids along the axes of the original $X$ spokes gives one check
block $D_x$ per original $X$ check $x$. Each block is connected
because its grids share the corner $x$. These edges, counted once
on shared spokes, are labeled by the data sites $U_X$ in open square
interiors and open $X$ spokes. The remaining sites form the disjoint
stars $T_q^X$, each consisting of the original qubit $q$ and its
open $Z$-spoke data sites. They satisfy
\[
 |T_q^X|=1+\deg_Z(q)\frac{L-1}{2}\in[L,C(D)L].
\]

Let $F_0^X$ repeat a seed coefficient $b_x$ on $D_x$, and let $F_1^X$
repeat a seed data bit on $T_q^X$ with zeros on $U_X$. Let $F_2^X$
embed the seed $Z$ syndrome on the original $Z$ checks, with zeros
on the other $Z$ checks. The incidence identities are
\[
 \begin{aligned}
  (H_X^{\rm sub})^{\mathsf T}F_0^X
   &=F_1^X(H_X^0)^{\mathsf T},\\
  H_Z^{\rm sub}F_1^X&=F_2^XH_Z^0.
 \end{aligned}
\]
For the first identity, the endpoints of a grid edge have the same
repeated coefficient. At $q$, the incident $X$ spokes contribute
their seed coefficients once each. At a data site on a $Z$ spoke
from $q$ to $z$, the unique square for each triple $(x,q,z)$ supplies
one coefficient $b_x$, giving the same sum as at $q$. For the
second identity, an interior $Z$ check off the spokes sees only
$U_X$. An interior $Z$ check on a spoke sees two equal entries on
that star and zeros off it. An original $Z$ check reads one copy
of the seed bit from each incident spoke. Exchanging $X$ and $Z$
defines $F_i^Z$ and gives the two dual identities.

Let $e$ be a subdivided $X$ cocycle, so $H_Z^{\rm sub}e=0$.
On each coefficient grid, the bits of $e$ on its edges sum to
zero around every elementary plaquette, by the interior $Z$ check
at its center. Since the plaquettes generate the cycles of the
rectangular grid, summing these bits along a path from $x$ gives
path-independent vertex coefficients. Give $x$
coefficient zero in every incident grid. The potentials then agree
along the shared axes because they start at the same corner and have
the same successive differences. This defines a coefficient vector $a$
on all subdivided $X$ checks. Adding $(H_X^{\rm sub})^{\mathsf T}a$
to $e$ clears $U_X$. The resulting vector is still a cocycle.
The interior checks along each $Z$ spoke now impose equality on
consecutive data bits, including the original qubit at its endpoint.
Thus the result is $F_1^X(e_0)$ for a seed vector $e_0$.
The original $Z$ checks imply $H_Z^0e_0=0$.

The two incidence identities show that $F_1^X$ induces a map on
logical classes, and the cleaning proves surjectivity. To see
injectivity, if $F_1^X(v)=(H_X^{\rm sub})^{\mathsf T}a$, the
vanishing on $U_X$ forces $a$ to be constant on each connected $D_x$.
Then $a=F_0^Xb$ for a seed coefficient vector $b$, so the first
identity and disjoint stars give $v=(H_X^0)^{\mathsf T}b$.
In particular, the subdivided code has $k=k_0$.

To control the weight after cleaning, let $w_x$ count the nonzero
edge bits of $e$ in $D_x$, and let $b_f$ count them in its sector $f$.
Let $K$ bound the number of sectors per block. Such a uniform bound
follows from the seed degrees and uniqueness of the triples
$(x,q,z)$. Then $b_f\le w_x$ and $\sum_{f\subset D_x}b_f\le K w_x$.
We may shift the potential on $D_x$ by a constant while keeping its
edge differences. If $2w_x<s_L$, Lemma~\ref{fto:lem:grid} gives a
background color on each sector and at most $b_f$ exceptions on each
of its two outer sides. Two sectors sharing a full axis have the
same background since their cut counts sum to less than $s_L$.
Such sectors correspond to edges with a common endpoint in the
check link, so connectedness gives one background on $D_x$.
Shift by that common background.
The two sides then carry at most $2K w_x$ nonzero coefficients,
summed over the sectors of $D_x$. If $2w_x\ge s_L$, the total
length of these sides already bounds their coefficient count by
$2K s_L\le 4K w_x$.

Every incidence between an $X$ check and $T^X=\bigsqcup_q T_q^X$
appears on one of these outer sides, as in
\eqref{fto:eq:trace-incidences}.
Counting incidences with multiplicity bounds the weight contributed
by the shifted potential on $T^X$ by $4K\sum_x w_x$.
Use this potential in the cleaning above. If $e$ is nontrivial, so
is its seed class, and hence
\[
 Ld_0\le\wt(F_1^X(e_0))
 \le \wt(e|_{T^X})+4K\wt(e|_{U_X})\le 4K\wt(e).
\]
The same argument applies in the $Z$ sector. A nontrivial mixed
Pauli has a nontrivial pure component of no greater weight.
Conversely, a minimum seed logical can be taken pure, and its
lift has weight at most $C(D)Ld_0$. We have proved
\begin{equation}\label{eq:subparameters}
 H_X^{\rm sub}(H_Z^{\rm sub})^{\mathsf T}=0,\qquad
 n=\Theta(NL^2),\quad k=k_0,\quad d=\Theta(d_0L).
\end{equation}

Combining \eqref{eq:balance}, \eqref{eq:seedparameters}, and \eqref{eq:subparameters} gives
\[
 n_m=\Theta(M_mL^2)=\Theta(L^\beta),\qquad
 k_m=\Theta(M_m)=\Theta(L^{\beta-2}),\qquad
 d_m=\Theta(M_mL)=\Theta(L^{\beta-1}).
\]
This proves the parameter formulas in Theorem~\ref{thm:saturation}
for the subdivided codes at $\beta>2$.

Appendix~\ref{app:energy-barriers} uses the dual repetition maps
to project error paths to the seed code. Seed small-set expansion
then gives the barrier lower bound, which transfers from the
subdivided list to the final generating list.

\subsection{Minimality of dimension}
\label{app:carrier}
\label{sec:carrier-definition}
\label{sec:router}
\label{sec:tanner-routing}
\label{app:graph}
\label{sec:toric-endpoint}

We realize the carrier metric in the actual check graph while
preserving the subdivided code. Lemma~\ref{lem:carrier} gives
the target ball estimates. The placement below respects shared
spokes and gives each carrier cell a nonempty fiber of uniformly
bounded size. Lemma~\ref{lem:star} then realizes the cell adjacency
using redundant checks.

Enumerate the $b$ children of each vertex of the quotient tower
$H_m\to H_{m-1}\to\cdots\to H_0$. This gives the sheet labels
\[
 g\longleftrightarrow(w_1,\ldots,w_m)\in\{0,\ldots,b-1\}^m,
\]
where the first $i$ digits record the image of $g$ in $H_i$.
Take one copy of the unit-mesh square $[0,L]^2$ per label.
For $1\le i\le m$, set
\[
 W_i=\{\frac{kL}{J_i}:1\le k<J_i,\ j_i\nmid k\}.
\]
The sets $W_i$ partition the interior integers: each such integer is divisible by a unique coarsest $q_i=\frac{L}{J_i}$ but not by $q_{i-1}=j_iq_i$. Along a vertical line $x\in W_i$ or a horizontal line $y\in W_i$, identify sheets that differ only in digit $i$. Retain every square cell. Denote the quotient complex, with its unit-edge graph metric, by $K_m$.

At a vertex $(x,y)$, each coordinate activates at most one digit. Thus a quotient vertex identifies at most $b^2$ sheet vertices, degrees are uniformly bounded, and the number of distinct square cells is exactly $M_mL^2$. We call these the \emph{coarse cells}. Let $\widehat K_m$ be the twofold refinement of every edge, with each coarse cell divided into four quadrants. Its coordinates run from $0$ to $2L$, its walls lie at $2W_i$, and its coarse-cell centers are odd--odd. No two such centers are identified across sheets.

\begin{lemma}\label{lem:carrier}
Both $K_m$ and $\widehat K_m$ have diameter $\Theta(L)$ and uniform ball volume $\Theta(r^\beta)$ for $1\le r\le L$, up to a constant rescaling of radii.
\end{lemma}
\begin{proof}
The refinement changes metric scales and multiplicities by bounded
factors, so consider $K_m$. At radius $r$, choose $k$ with
$q_k\le r<q_{k-1}$, using $k=1$ at $r=L$. To count the sheets
reachable at this scale, divide the bounds for $J_m$ and $J_k$ in
\eqref{eq:balance} and use $\lambda^\alpha=b$ to get
\begin{equation}\label{eq:suffix}
 q_k=\frac{L_m}{J_k},\qquad B_k=b^{m-k},\qquad
 a_*^\alpha B_k\le q_k^\alpha\le a_*^{-\alpha}B_k
 \quad(0\le k\le m).
\end{equation}
Since $r$ and $q_k$ differ by at most the factor $j_+$,
this gives $b^{m-k}=\Theta(r^\alpha)$ for $\alpha=\beta-2$.

For the upper bound, a length-$r$ path from
$[(w^{(0)},x_0,y_0)]$ stays in
$[x_0-r,x_0+r]\times[y_0-r,y_0+r]$.
Each axis interval meets only $O(j_+)$ walls of order at most $k$.
Such walls lie on the $q_k$-grid and $r\le j_+q_k$. Their $O(1)$
digits are the only ones among the first $k$ positions that can
change. The remaining $m-k$ digits have at most $b^{m-k}$ values.
Counting planar coordinates and digit choices gives
\[
 |B_{K_m}(v_0,r)|\le Cr^2b^{m-k}\le C'r^\beta.
\]

For the lower bound, the nearest wall of order $i$ is within $q_i$ of any coordinate: successive multiples of $q_i$ cannot both be excluded by $j_i\mid k$. Fix a sufficiently large integer $c$, for example $c=4$. Round-trips to vertical walls can prescribe every digit $i>k+c$ at total cost
\[
 \sum_{i>k+c}2q_i\le2q_k\sum_{s>c}3^{-s}\le \frac{r}{8}.
\]
Crossing another wall without changing sheets preserves the digits
already chosen. On every selected sheet, the remaining budget
reaches a one-sided rectangle of side $\Omega(r)$, also near the
boundary. This gives at least $c'r^2b^{m-k-c}$ sheet-labeled
endpoints. Each quotient vertex has multiplicity at most $b^2$, so
there are $\Omega(r^\beta)$ distinct vertices. If $k+c>m$, then
$b^{m-k}$ is bounded and a single sheet gives the same bound after
adjusting constants.

Coordinate projection is 1-Lipschitz, so the diameter is at least
$L$. Nearest-wall visits can change all digits at cost
$\sum_i2q_i=O(L)$, and planar travel costs at most $2L$. This gives
the upper diameter bound.
\end{proof}

A left-right face can move between sheets by changing one digit at
a time. Fix labels $(i,j)$ and write $Sg=a_ig$, $Tg=gc_j$. The
quotients are normal, so the translations induce permutations on
every $H_i$. Their first $i$ output digits depend only on the first
$i$ input digits, and $S$ and $T$ commute. For $0\le h,k\le m$,
define the hybrid label
$F_{h,k}(g)$ by taking its digit in position $a$ from
\begin{equation}\label{eq:router}
 \begin{cases}
 STg,&a\le\min(h,k),\\
 Sg,&k<a\le h,\\
 Tg,&h<a\le k,\\
 g,&a>\max(h,k).
 \end{cases}
\end{equation}
The map $F_{h,k}$ is bijective. Given the first $a-1$ input
digits, each possible translation acts as a permutation of the $b$
children in $H_a\to H_{a-1}$. The output thus determines the input
digits successively. Advancing either stage can only change digit $h+1$ or $k+1$,
respectively.

These one-digit transitions must occur at walls of the corresponding orders. Choose the even stage coordinates
\[
 x_h=2L\sum_{a=1}^hJ_a^{-1}\in2W_h\qquad(1\le h\le m).
\]
Indeed, $0<x_1<\cdots<x_m<L$ because $j_a\ge3$ and $\sum_{a\ge1}3^{-a}=\frac{1}{2}$. Writing $\frac{x_h}{2}=k_h(\frac{L}{J_h})$ gives
\[
 k_h=1+j_h\sum_{a<h}(\frac{J_{h-1}}{J_a})\equiv1\pmod{j_h},
\]
which verifies membership in $W_h$.

Let $h(x)=|\{a:x_a\le x\}|$. The face $f(g,i,j)$, subdivided on $[0,2L]^2$, is mapped by
\[
 (x,y)\longmapsto[(F_{h(x),h(y)}(g),x,y)]\in\widehat K_m.
\]
At $x=x_a$, the change affects only digit $a$, which the vertical
wall permits. The horizontal case is identical. On a unit cell
meeting a stage line, assign the lower-left sheet. The wall
identifications make its boundary values agree in the quotient.
Commutation gives the boundary identities
\[
 F_{h,m}(g)=F_{h,0}(Tg),\qquad F_{m,k}(g)=F_{0,k}(Sg),
\]
The four corners use the group vertices $g,Sg,Tg,STg$.
Along a shared edge the varying generator is the common edge
label. The corresponding boundary identity uses the same
basepoint along that edge, so the face maps agree pointwise.
For each $(i,j)$, bijectivity gives at most one routed face
visiting a given sheet cell, so the total is at most $\Delta^2$.

Each Tanner square joins two such left-right faces $f_1,f_2$ along a
shared side. Route the half $u\ge v$ with $f_1$ and the half $u\le v$
with $f_2$. The coordinate map depends on that shared side
\begin{equation}\label{eq:affine}
\begin{aligned}
 &\text{Bottom: }(u+v,|u-v|),&&\text{Left: }(|u-v|,u+v),\\
 &\text{Top: }(2L-u-v,2L-|u-v|),&&\text{Right: }(2L-|u-v|,2L-u-v).
\end{aligned}
\end{equation}
The diagonal $u=v$ maps to the shared boundary, where the face routers agree, while both qubit corners map to the face center $(L,L)$. Thus the two halves form a continuous placement in the quotient.

To verify agreement across Tanner squares, it suffices to check the
image of each spoke. At parameter $s$, an $X$-spoke maps to $(s,s)$
for Bottom and Left and to $(2L-s,2L-s)$ for Top and Right.
At distance $t$ from the Tanner $Z$ corner $(u,v)=(L,L)$,
a $Z$-spoke maps to $(2L-t,t)$ for Bottom and Right and to $(t,2L-t)$ for Left and
Top. Each abstract spoke has the same seed face as its data-qubit
endpoint in every incident square. The coincident planar coordinates
are therefore evaluated by the same face router, giving one image
of the spoke.

The parity of the image determines which carrier sites are used
for checks and which for qubits. In each case,
\[
 x\equiv y\equiv u+v\pmod2.
\]
Data sites therefore land at odd--odd coarse-cell centers, while checks land at even--even carrier vertices. Compose \eqref{eq:affine} with \eqref{eq:router}, retaining distinct physical qubits whenever their images coincide.

Write $Q(c)$ for the qubit fiber at a coarse-cell center. For
nonemptiness, the four side-to-center triangles cover each
left-right face, and full local support puts that face in a
Tanner square on each side. An odd--odd point has a mixed-parity
integer preimage in the appropriate triangle. For example, the
Bottom inverse is $u=\frac{x+y}{2}$, $v=\frac{x-y}{2}$ on its
lower half, with $u+v=x$ odd. Router bijectivity gives the preimage
on every sheet. Bounded seed incidence and routing congestion
then bound the fibers above, so
\[
 1\le |Q(c)|\le\nu
\]
for a constant $\nu$.

The placement supplies a bounded nonempty fiber $Q(c)$ over each
coarse cell. We now realize the cell-intersection metric in the
specified check graph. For a carrier vertex $v\in K_m$, let
\[
 Q_v=\bigcup_{c\ni v}Q(c).
\]
Every subdivided check centered at $v$ is supported in $Q_v$. Retain all subdivided rows and append the pairwise mod-two sum of every pair of original checks at each center, omitting zero rows. Denote the resulting matrices by $H_X,H_Z$.

\begin{lemma}\label{lem:star}
The final matrices generate the same stabilizer group as $H_X^{\rm sub},H_Z^{\rm sub}$ and have uniformly bounded row and column weights. Their connectivity graph $G_m$ is the clique blowup of the coarse-cell intersection graph $\mathcal J_m$: each $Q(c)$ is a clique, and distinct fibers are completely joined exactly when the cell closures share a quotient carrier vertex.
\end{lemma}
\begin{proof}
We first show that each qubit in $Q(c)$ occurs in an original
check at every corner of $c$.

For an interior data site $(u,v)$, mixed parity gives $u\ne v$.
Its four grid neighbors stay in the same closed half of the
folded square and map to the four corners $(x\pm1,y\pm1)$ of $c$.
For a spoke-interior data site, the two tangential neighbors
supply opposite corners. Full support of the corresponding local
codes gives an opposite-type check containing the face on each of the
two left-right sides adjacent to the spoke's seed corner. The
pairing on each side supplies a grid neighbor in that square.
For an $X$-spoke at the corner shared by Bottom and Left, the image
is $(s,s)$. Its tangential neighbors map to $(s-1,s-1)$ and $(s+1,s+1)$.
The two side neighbors map by \eqref{eq:affine} to $(s+1,s-1)$
and $(s-1,s+1)$, respectively. For a $Z$-spoke between Bottom and
Right with image $(x,y)=(2L-t,t)$, the tangential steps change $x$
and $y$ with opposite signs. The two side neighbors map to
$(x-1,y-1)$ and $(x+1,y+1)$, respectively. Reflecting both
coordinates for the other $X$-spoke or interchanging them for the
other $Z$-spoke covers the remaining cases. At an original seed
qubit, full support at the four corner types gives spokes in all
four directions $(L\pm1,L\pm1)$. The even stage lines keep the
sheet changes on cell boundaries, preserving these incidences.

The check type at a carrier center is determined by its
coordinates. At even--even coordinates define
\[
 \chi(x,y)=\frac{x+y}{2}\bmod2.
\]
For Bottom and Left, $\frac{x+y}{2}=\max(u,v)$, while for Top and Right it is $2L-\max(u,v)$, with the same parity. Thus $\chi=0$ at $X$-checks and $\chi=1$ at $Z$-checks. Routing and quotient identifications preserve coordinates. Every added row is therefore a same-type CSS row sum, preserving the stabilizer group and $(n,k,d)$.

For two distinct qubits $q,q'\in Q_v$, choose original checks
$h_1,h_2$ at $v$ containing $q$ and $q'$, respectively. A check
containing both already supplies the edge. In the remaining case
$h_1(q')=h_2(q)=0$, so the added sum $h_1+h_2$ contains both.
Thus $Q_v$ is a clique. Every final check is supported in one
$Q_v$, so this accounts for all edges.

Let $D_{\rm sub}$ bound qubit degree before completion.
Such a bound follows from bounded seed incidence: a site belongs
to a bounded number of square grids, each contributing at most
four incident edges in \eqref{eq:submat}. Each original row at $v$
has nonempty support in $Q_v$. Counting incidences therefore bounds
their number by $D_{\rm sub}|Q_v|$. The fiber and carrier degree
bounds make this uniform in $v,m$. Each qubit belongs to the sets
$Q_v$ at the corners of its carrier cell, and each center adds a
bounded number of pair products. These observations give bounded
row and column weights and $O(n)$ added rows.
\end{proof}

Distances between distinct fibers equal the distances of their cells in $\mathcal J_m$, and distinct qubits in a single fiber have distance one. At coarse-cell centers,
\[
 d_{\mathcal J_m}(c,c')\le d_{\widehat K_m}(c,c')
 \le4d_{\mathcal J_m}(c,c').
\]
The upper bound uses the four-step path through a shared corner.
For the lower bound, assign a coarse cell to each edge of a
shortest refined-carrier path. Consecutive cells share the refined
vertex where their edges meet. If it is a coarse edge midpoint,
the cells also share an endpoint of that edge. Thus the chosen
cells form a walk in $\mathcal J_m$.

An actual graph ball of radius $r$ around a qubit in $Q(c)$ meets
only fibers over centers within carrier distance $4r$ of $c$, and
each fiber has at most $\nu$ qubits. For the lower bound when
$r\ge4$, every vertex in the carrier ball of radius $r-2$ about
$c$ lies within two steps of a coarse-cell center. That center
is within carrier distance $r$ of $c$, so its nonempty fiber
meets the actual graph ball. Bounded carrier degree bounds
the number of vertices assigned to any one center. These two
comparisons transfer the ball estimates of Lemma~\ref{lem:carrier}.
Uniform degree covers bounded radii, and for radii comparable to
$L$ the lower bound follows by monotonicity and the upper bound
by the total size. The same distance comparison and the uniformly
dense centers give diameter $\Theta(L)$. All constants are uniform
in $m$ by \eqref{eq:suffix} and the degree, congestion, and fiber
bounds, giving \eqref{eq:balls}.

At $\beta=2$, take the square-lattice toric code
\cite[Section~1]{KitaevToric} with odd $L\to\infty$. Its edge qubits and
star and plaquette checks give $[\![2L^2,2,L]\!]$. The connectivity
graph projects to the periodic square grid by orienting edges right
and up and assigning each edge qubit to its tail. Each vertex has
two qubits over it. Check adjacency changes the projected position
by a bounded distance, and a grid step lifts to a bounded path
using the star checks. Hence
the graph has uniform Ahlfors-$2$ growth and diameter $\Theta(L)$.

Saturation of the general bound also determines the best dimension
among connected generating presentations.

\begin{proposition}
\label{sat:prop:minimum-dimension}
Suppose a code family with $d\longrightarrow\infty$ has a connected
uniformly Ahlfors-$\beta$ generating presentation, $\beta\geq2$, and
$kd^{\frac{2}{\beta-1}}=\Theta(n)$. Then its minimum intrinsic 
dimension over connected generating presentations equals $\beta$.
\end{proposition}
\begin{proof}
A maximal separated net and the two-sided ball bounds give intrinsic covering of exponent $\beta$. Conversely, the whole graph has $n=\Theta((\diam G_m)^\beta)$ vertices, and a radius below one contains a single vertex; covering at that fixed radius excludes every exponent below $\beta$. Thus the given presentation has intrinsic dimension $\beta$.
Suppose another connected presentation family had dimension
$\gamma<\beta$. If $\gamma<2$, choose
$\max\{1,\gamma\}<t<2$. Intrinsic covering at radius $\frac{1}{2}$ gives
uniform upper growth $O(r^t)$. The two-color argument following
Lemma~\ref{app:lem:uniform-colored-cover} would then bound $d$
uniformly, a contradiction. Otherwise choose $\gamma<t<\beta$;
in particular $t\ge2$. Intrinsic covering gives doubling and upper
ball growth of exponent $t$. The general code-capacity part of
Theorem~\ref{thm:capacity}, now within its stated range, implies
$kd^{\frac{2}{t-1}}=O(n)$. But
\[
 \frac{kd^{\frac{2}{t-1}}}{n}
 =\frac{kd^{\frac{2}{\beta-1}}}{n}
   d^{\frac{2}{t-1}-\frac{2}{\beta-1}}\longrightarrow\infty,
\]
because the first factor is bounded below and the last exponent is
positive. This contradiction excludes every smaller presentation
dimension.
\end{proof}

\begin{proof}[\normalfont\textbf{Proof of Theorem~\ref{thm:saturation}(1)}]
For $\beta>2$, Section~\ref{sec:subdivision} gives
\eqref{eq:parameters} for the subdivided code.
Lemma~\ref{lem:star} shows that adding the redundant checks preserves
these parameters and gives bounded check weight and degree.
The resulting check graph is connected, and the carrier comparison
gives \eqref{eq:balls}. At $\beta=2$, the toric presentation above
gives \eqref{eq:parameters} and \eqref{eq:balls}, with bounded incidence
and a connected check graph.

In both cases, \eqref{eq:parameters} gives \eqref{eq:main-saturation}.
Proposition~\ref{sat:prop:minimum-dimension} gives intrinsic dimension
$\beta$ for the chosen presentation and establishes its minimality
among connected generating presentations.
\end{proof}

\subsection{Local check generation and quantum phase on fractal geometry}
\label{sec:fractal-order}
\label{sec:tanner-generation}
\label{uht:sec:soundness}
\label{uni:sec:stability}

The stability argument needs a short expression in the listed checks
for each stabilizer below the mesh scale. For the subdivided Tanner
codes, the key step is to match grid backgrounds along shared spokes
and use the boundary trace to eliminate the remaining seed contribution.
On the square torus, short cycles in either lattice bound fillings in
small rectangles.

Proposition~\ref{uni:prop:stability-bridge} uses the resulting
generation bound in the formal stability theorem of Yin and
Lucas~\cite[Appendix~C]{YinLucas}. The effective distance
$\min(d,d_c)$ uses both the ordinary distance and the generation
cutoff. The proof checks the filling sum and converts the
perturbation norm on the same actual interaction graph.

For the Tanner construction, the estimates of
Lin, Wills, and Hsieh~\cite{LWH}
and Li, Lin, Wills, and Hsieh~\cite[Supplementary Section B.5, Lemma 20 and Corollary 22]{LLWH}
give an $O(Lw)$ coefficient cost and an $O(w)$ boundary trace for
input weight $w$. Below the mesh, matching the grid backgrounds
along shared spokes reduces the coefficient cost to $O(w^2)$
while the trace stays linear in $w$. The linear trace will force
the remaining repeated seed vector to vanish.

Fix $m$, abbreviate $L=L_m$, and work over $\F_2$. In the $X$ sector let
\begin{equation}\label{fto:eq:boundary-maps}
 \delta_{\mathrm{seed}}=(H_X^0)^{\mathsf T},\qquad
 \delta_L=(H_X^{\mathrm{sub}})^{\mathsf T}.
\end{equation}
These maps send check-coefficient vectors to the resulting data-qubit support vectors. The seed matrices and the odd subdivision are those of Section~\ref{app:code}. In particular, subdivided sites are identified only along their prescribed original spokes; coincident carrier images do not identify physical qubits or checks.

Set $s_L=\frac{L+1}{2}$. A Tanner square has corners $x=(0,0)$, $q_1=(L,0)$, $z=(L,L)$, and $q_2=(0,L)$. Its subdivided $X$ checks are
\begin{equation}\label{fto:eq:coefficient-grid}
 (u,v)=(2i,2j),\qquad 0\le i,j<s_L.
\end{equation}
Join two neighboring $X$ checks through their intervening data qubit
to form each edge of the $s_L\times s_L$ coefficient grid. For each
seed $X$ check $x$, glue its incident grids along the full axes that
represent the original $X$ spokes and call the resulting graph
$D_x$. Every subdivided $X$ check lies in exactly one $D_x$.

Let $U_X$ consist of data qubits in square interiors or $X$-spoke
interiors. Each such qubit labels one edge in a $D_x$, with its two
$X$ neighbors as endpoints. We call these equality edges because the
qubit has zero support in $\delta_L a$ exactly when the two check
coefficients agree. On a shared spoke, each intervening data qubit
and its edge are counted once in the glued graph, as prescribed by
\eqref{eq:submat}. The remaining data are the disjoint stars
\begin{equation}\label{fto:eq:stars}
 T^X=\bigsqcup_q T_q^X,\qquad
 |T_q^X|=1+\deg_Z(q)\frac{L-1}{2}\ge L,
\end{equation}
where $T_q^X$ consists of the original seed qubit $q$ and the data in its $Z$-spoke interiors. The last inequality uses $\deg_Z(q)\ge2$.

Define $F_0b$ by assigning the seed coefficient $b_x$ to every $X$ check in $D_x$. Define $F_1v$ by repeating $v_q$ on $T_q^X$ and assigning zero on $U_X$. These are the repetition maps of the subdivision construction~\cite{LLWH}; the identity needed here can also be checked directly:
\begin{equation}\label{fto:eq:chain-map}
 \delta_LF_0=F_1\delta_{\mathrm{seed}}.
\end{equation}
On $U_X$, the two contributions from a common $D_x$ cancel. At an original seed qubit $q$, the last check on each incident $X$ spoke contributes $b_x$ exactly once, so their sum is $(\delta_{\mathrm{seed}}b)_q$.

At an interior data site on a $q$-to-$z$ spoke, fix an $X$-row
$x$ containing $q$. The unique square for $(x,q,z)$ in
Section~\ref{sec:pairing} supplies one adjacent interior $X$ check
with coefficient $b_x$. Distinct square interiors are distinct
physical sites. Summing over these $X$ rows gives
$(\delta_{\mathrm{seed}}b)_q$ there as at the seed qubit. This
proves \eqref{fto:eq:chain-map} from the listed incidences.
Disjointness and \eqref{fto:eq:stars} give
\begin{equation}\label{fto:eq:repetition-weight}
 v\ne0\quad\Longrightarrow\quad \wt(F_1v)\ge L.
\end{equation}

\begin{lemma}\label{fto:lem:grid}
Color an $s_L\times s_L$ nearest-neighbor grid by $0$ and $1$. Suppose $b<s_L$ edges have different endpoint colors. There is a color $t$ such that at most $b^2$ vertices differ from $t$, and at most $b$ vertices on any specified row or column differ from $t$. If two such grids are identified along an entire $s_L$-vertex side and have cut counts $b,b'$ with $b+b'<s_L$, their colors $t,t'$ agree.
\end{lemma}

\begin{proof}
Call a row or column mixed if it contains both colors. Every mixed row requires a horizontal cut edge, so at most $b$ rows are mixed. At most $b$ columns are mixed for the same reason. A pure row and a pure column therefore exist, and their intersection forces a common color $t$. Intersecting any other pure row or column with these shows that all pure rows and columns have color $t$.

Every vertex of the other color belongs to both a mixed row and a mixed column, leaving at most $b^2$ possibilities. In a specified row, each exceptional vertex lies in a distinct mixed column, so there are at most $b$ exceptions; the column statement is identical. If $t\ne t'$ on two identified sides, each of their $s_L$ common vertices is exceptional in at least one grid. This would imply $s_L\le b+b'$, a contradiction.
\end{proof}

\begin{proposition}\label{fto:prop:soundness}
Let $D$ uniformly bound the seed check weights and qubit degrees. Choose $K_*\ge1$ bounding the number of Tanner squares incident to any seed check; $K_*=D^2$ is sufficient. Put
\begin{equation}\label{fto:eq:soundness-cutoff}
 d_c(L)=\min\left\{\frac{L+1}{4},\frac{L}{1+2K_*}\right\}.
\end{equation}
Every stabilizer of weight $w<d_c(L)$ is a product of at most $2K_*w^2$ original subdivided checks, and hence of at most that many members of the final list $\mathcal S_m$. A pure $X$ or pure $Z$ stabilizer requires at most $K_*w^2$ generators of its own type.
\end{proposition}

\begin{proof}
First, the bound on sectors follows by counting the triples $(x,q,z)$ used above. Each Tanner square incident to a fixed seed check $x$ accounts for two such triples, and every applicable triple is used once. Consequently
\begin{equation}\label{fto:eq:sector-count}
 2\,\#\operatorname{faces}(x)
 =\sum_{q\in\supp(x)}\deg_{\mathrm{opposite}}(q)
 \le D^2.
\end{equation}
The prescribed labels are retained in this count.

Take any expression $e=\delta_L a$ for a pure $X$ stabilizer
of weight $w$. Let $w_x$ count the equality edges of $D_x$ whose
endpoints have different coefficients in $a$. Each of those
edges represents one nonzero site of $e_{U_X}$, so
\begin{equation}\label{fto:eq:weight-partition}
 w_U=\sum_xw_x=\wt(e_{U_X}),\qquad
 w_T=\wt(e_{T^X}),\qquad w_U+w_T=w.
\end{equation}
For a square sector $f\subset D_x$, let $b_f$ count its edges with
different endpoint coefficients. Each such edge contributes to $w_x$.
An edge shared by several sectors contributes once to each of their
counts and once to $w_x$. The sector count
\eqref{fto:eq:sector-count} bounds this multiplicity by $K_*$. Thus
\begin{equation}\label{fto:eq:cut-count}
 b_f\le w_x,\qquad
 \sum_{f\subset D_x}b_f\le K_*w_x.
\end{equation}

The first term of \eqref{fto:eq:soundness-cutoff} gives $2w<s_L$.
Lemma~\ref{fto:lem:grid} therefore gives a background color
on each sector. Two sectors sharing a full axis have
$b_f+b_{f'}\le2w_x\le2w<s_L$, so their background colors coincide.
In the seed-check link, sectors are edges and a shared axis
corresponds to a shared spoke, hence to a common endpoint.
The link is connected by Section~\ref{sec:pairing}. Every spoke
is used because each supported qubit has an opposite-type check
and the labeled matching supplies its square. The line graph
of the link therefore carries a common background color $t_x$
on all sectors of $D_x$.

Let $t=(t_x)$ and set $a'=a+F_0t$. Subtracting this common
background over $\F_2$ leaves at most $b_f^2$ nonzero coefficients
on each sector. Summing, with an upper bound that allows repeated
counts on shared axes, gives
\begin{equation}\label{fto:eq:bulk-cleaning}
 \begin{split}
 \wt(a')&\le\sum_x\sum_{f\subset D_x}b_f^2
 \le K_*\sum_xw_x^2\\
 &\le K_*w_U^2\le K_*w^2.
 \end{split}
\end{equation}
The coefficient estimate bounds how many checks are selected.
We still need to show that their product gives $e$. By
\eqref{fto:eq:chain-map}, the change in the data-qubit support
vector is confined to $T^X$. We bound the support of $\delta_La'$
on those sites using the check coefficients on grid sides.

Every $X$-check incidence with $T^X$ is represented on an outer
side of one of its coefficient grids
\begin{equation}\label{fto:eq:trace-incidences}
 (L-1,2j)\longleftrightarrow(L,2j),\qquad
 (2i,L-1)\longleftrightarrow(2i,L),
 \quad 0\le i,j<s_L.
\end{equation}
The endpoint cases include the original seed qubits.
The corner $(L-1,L-1)$ has two distinct $T^X$ neighbors and is
counted on both sides. Counting shared-spoke incidences more
than once gives an upper bound. Lemma~\ref{fto:lem:grid} leaves
at most $b_f$ nonzero coefficients of $a'$ on each outer side.
Every nonzero data entry has an active incidence, so
\begin{equation}\label{fto:eq:trace-cleaning}
 \wt\bigl((\delta_La')_{T^X}\bigr)
 \le2\sum_x\sum_{f\subset D_x}b_f
 \le2K_*w_U.
\end{equation}

The identity~\eqref{fto:eq:chain-map} expresses the difference
between the two outputs as a repeated seed vector
\begin{equation}\label{fto:eq:residual}
 F_1(\delta_{\mathrm{seed}}t)=e+\delta_La'.
\end{equation}
The left-hand side is supported on $T^X$. Restrict the right-hand
side to this set, apply \eqref{fto:eq:trace-cleaning}, and use the
second term of \eqref{fto:eq:soundness-cutoff} to obtain
\begin{equation}\label{fto:eq:residual-weight}
 \wt\bigl(F_1(\delta_{\mathrm{seed}}t)\bigr)
 \le w_T+2K_*w_U\le(1+2K_*)w<L.
\end{equation}
Every nonzero repeated seed vector has weight at least $L$ by
\eqref{fto:eq:repetition-weight}. Hence $\delta_{\mathrm{seed}}t=0$
and $\delta_La'=e$. The count in~\eqref{fto:eq:bulk-cleaning}
then gives the required number of $X$ generators. It is the
linear boundary trace that keeps the residual weight below $L$
throughout the stated cutoff.

For the $Z$ sector, reverse the coordinates about the odd--odd
corner and interchange $X$ and $Z$. Oddness of $L$ gives the same
coefficient grids. The connected $Z$ links give common sector
colors, and $\deg_X(q)\ge2$ gives dual repetition stars of size
at least $L$. The same estimates then bound the $Z$ generator count.

A general CSS stabilizer factors into a pure $X$ stabilizer and a
pure $Z$ stabilizer, each of weight at most $w$. Multiplying the
two expressions in the original commuting stabilizer group
uses at most $2K_*w^2$ checks. Each expression uses positive
pure CSS generators, so their product also recovers the phase.
Section~\ref{app:graph} retains the original subdivided rows,
so both expressions use members of the specified list $\mathcal S_m$.
\end{proof}

In the terminology of~\cite{YinLucas}, Proposition~\ref{fto:prop:soundness} gives check soundness with
\begin{equation}\label{fto:eq:soundness-function}
 f(w)=A_*w^2,\qquad A_*=2K_*,\qquad d_c(L)=\Theta(L).
\end{equation}
The seed incidence bound $D$ gives a common $K_*$, hence a
uniform generation constant $A_*$ and a cutoff proportional to $L$
by \eqref{fto:eq:soundness-cutoff}.

For the toric endpoint, a filling bound for short cycles gives
quadratic generation.

\begin{lemma}
\label{uht:lem:box}\label{uht:lem:local-exactness}
On the square lattice of the torus of side length $L$, every cycle of weight $w<L/4$ bounds a sum of at most $w^2$ plaquettes.
\end{lemma}
\begin{proof}
Consider a nonempty connected component with $w_i$ occupied edges.
Choose a spanning tree and lift it to the square grid covering the
torus. Each edge outside the tree closes a loop of length at most
$w_i<L$. Such a loop has zero winding in both directions, since
nonzero winding requires at least $L$ unit steps. The whole component
therefore lifts to a cycle in the square grid.

The minimum axis-aligned rectangle containing the lifted component has
width and height at most $w_i$. Its first homology over $\F_2$ is
zero, so the lifted cycle bounds a sum of at most $w_i^2$ unit squares.
Projecting these squares to the torus recovers the original component
as their boundary. Summing over components gives the bound
$\sum_i w_i^2\le w^2$.
\end{proof}

\begin{proposition}
\label{uht:prop:active-soundness}
For the square toric code of side length $L$, every stabilizer of weight
$w<L/4$ is a product of at most $2w^2$ listed checks.
\end{proposition}
\begin{proof}
Commutation with star checks makes the support of a $Z$ stabilizer a cycle in the primal lattice. Lemma~\ref{uht:lem:box} fills
it with plaquettes, whose checks multiply to the stabilizer. For an $X$
stabilizer, associate each edge in its support with the crossing dual
edge. Commutation with plaquette checks makes the resulting support a
cycle in the dual square lattice. Applying the same lemma on the dual
lattice fills this cycle with dual plaquettes, which correspond to the
original star checks.

Both pure factors of a general CSS stabilizer have weight at most $w$.
Multiplying the two expressions in the positive stabilizer group gives
the claimed count and recovers the phase of the original stabilizer.
\end{proof}

\begin{proposition}
\label{uht:prop:completed-soundness}
For each family of Theorem~\ref{thm:saturation}, there are constants
$A_*,c_*>0$, independent of $L$, such that every stabilizer of weight
$w<c_*L$ is a product of at most $A_*w^2$ checks on the specified list.
\end{proposition}
\begin{proof}
For the subdivided Tanner codes, Proposition~\ref{fto:prop:soundness}
uses retained checks on the actual list. Take $A_*=2K_*$ and
$c_*=\min\{\frac14,\frac{1}{1+2K_*}\}$.
For the toric endpoint, Proposition~\ref{uht:prop:active-soundness}
uses the star and plaquette checks with $A_*=2$ and $c_*=\frac14$.
\end{proof}

Proposition~\ref{uht:prop:completed-soundness} supplies the generation
bound for the perturbation argument. Let $L$ denote the scale of each
family member. Write $d_c$ for the
generation cutoff and $f(w)$ for the number of listed checks sufficient
to generate a stabilizer of weight $w<d_c$. We use
\begin{equation}\label{uni:eq:soundness-input}
 d_c=c_*L,\qquad f(w)=A_*w^2.
\end{equation}

\begin{proposition}
\label{uni:prop:stability-bridge}
Let the generating lists have uniformly bounded check weight
and qubit degree, and let their actual graphs obey
$|B_G(v,t)|\le C_b(1+t)^\beta$ uniformly. Suppose
\eqref{uni:eq:soundness-input} holds, $d\ge c'_d L$, and
$\frac{L}{\log n}\to\infty$. Consider the positive commuting-check
Hamiltonian \eqref{fto:eq:hamiltonian} and perturbations
\eqref{fto:eq:perturbation} of a given range $R_V$.
There are constants $\eta_0,C,c>0$, independent of $L$, such that for
all sufficiently large $L$, $\eta(V_L)\le\eta_0$ and every $s\in[0,1]$,
the lowest $2^k$
eigenvalues of $H_L^0+sV_L$ form an isolated manifold satisfying
\begin{equation}\label{uni:eq:stable-band}
 E_{2^k}(s)-E_1(s)
 \le Cn\eta(V_L)e^{-cL},\qquad
 E_{2^k+1}(s)-E_{2^k}(s)\ge\frac{1}{2}.
\end{equation}
The projector has rank exactly $2^k$ throughout the path.
\end{proposition}

\begin{proof}
The formal Theorem~1 of~\cite[Appendix~C]{YinLucas} applies to
connected graphs meeting a size threshold. Every check acts within
one component, as does each perturbation term of bounded graph
diameter. The Hamiltonian along the path is therefore a sum on
disjoint tensor factors. We apply the theorem to components
meeting its threshold and use a direct norm estimate for the
smaller ones.

Write $n_j,k_j,d_j$ for the parameters on component $j$, taking
$d_j=\infty$ if $k_j=0$. A logical Pauli in one component is a
logical Pauli of the whole code, so $d_j\ge d$. A generation
expression for a stabilizer in one component restricts to that
component by dropping the other checks. Hence the cutoff and
generation bound apply there with the same constants. In each
component the joint eigenvalues of the unperturbed penalties
are nonnegative integers and their common kernel is the local
code. The gap above the kernel is at least one.

Identity checks contribute zero to the Hamiltonian. Grouping the
remaining identical penalties gives each distinct check a weight
$\lambda_g$ equal to its multiplicity. Each such check meets some
qubit, so bounded degree gives $1\le\lambda_g\le A_{\rm pen}$
uniformly. Deleting identities and cancelling even repeats in a
generation expression can only decrease its length. Thus the
generation bound applies to the grouped list.
Let $z_*$ uniformly bound the degree of the actual check graph.
Every check support is a clique, so $\Delta_*\ge z_*+1$ bounds
both the graph degree and the check support size in the
filling recurrence.

To check the weighted sphere sum in the stability theorem, we
need a lower bound on the filling sequence $y_t$ up to its cutoff.
For $f(y)=A_*y^2$, the recurrence in
\cite[Appendix~B.4, equation~(B24)]{YinLucas} reads
\begin{equation}\label{uni:eq:filling-recurrence}
 y_1=A_*^{-1/2},\qquad
 y_{t+1}=\left(y_t^2+\frac{\min\{d_c,y_t\}}{A_*\Delta_*}\right)^{1/2}.
\end{equation}
Only indices with $y_t<d_c$ enter the required sum. At such indices,
write $b_*=(A_*\Delta_*)^{-1}$. The sequence increases, so
\begin{equation}\label{uni:eq:filling-increment}
 y_{t+1}-y_t
 =\frac{b_*}{\sqrt{1+b_*/y_t}+1}
 \ge\frac{b_*}{\sqrt{1+b_*/y_1}+1}=:v_*>0.
\end{equation}
For a constant $a_*>0$, this gives
\begin{equation}\label{uni:eq:filling-power}
 y_t\ge a_*t\qquad\text{whenever }y_t<d_c,\quad t\ge1.
\end{equation}
The sphere-counting function satisfies
$\gamma(t):=\sup_v|S_G(v,t)|\le C_b(1+t)^\beta$ by the upper ball
estimate. For every $a>0$, comparison with the exponential integral
gives
\begin{equation}\label{uni:eq:filling-sum}
 \sum_{t\ge0:\,y_t<d_c}\gamma(t)e^{-ay_t}
 \le 1+C_b\sum_{t\ge1}(1+t)^\beta e^{-a a_*t}
 \le C_0(1+a^{-(\beta+1)})
 \le C_1e^{C_2/a}.
\end{equation}
The radius-zero term is included by setting $y_0=0$. The constants are
independent of $L$. This is the summability hypothesis of
\cite[Appendix~B.4, equation~(B25), and Appendix~C]{YinLucas}.

Equation~\eqref{uni:eq:soundness-input} and $d\ge c'_d L$ imply
\begin{equation}\label{uni:eq:effective-distance}
 d_s:=\min\{d,d_c\}\ge c_s L,
 \qquad \frac{d_s}{\log n}\longrightarrow\infty.
\end{equation}
Choose any fixed $\kappa>0$ and then a constant $c_d>\frac{2}{\kappa}$.
For all sufficiently large $L$, $d_s\ge c_d\log n$ and
$\kappa>\frac{2}{c_d}$, as required in the formal theorem. The component
effective distance satisfies $\min(d_j,d_c)\ge d_s\ge c_sL$ and
$\log n_j\le\log n$, so the same choices work on every component.

The stability theorem weighs each term of a syndrome decomposition
by $e^{\kappa|S|}$, where the term is strongly supported in $S$.
That support contains the support of the term and the checks
with which it anticommutes. The syndrome-resolved norm
$\|V_L\|_\kappa$ is the maximum over qubits $i$ of the sum of these
weighted term norms over supports containing $i$, with all
syndromes included. To compare it with $\eta(V_L)$, let
\[
 M_V=\sup_{L,i}|B_G(i,R_V)|<\infty.
\]
Each nonempty $X$ has at most $M_V$ qubits. Its Pauli expansion
has at most $4^{M_V}$ terms, each with coefficient bounded by
$\|v_{L,X}\|$ via the normalized trace. Every Pauli component has
a definite check syndrome. We assign it the strong support
$N_1(X)$ because every check meeting $X$ is a clique in the
actual graph, hence lies in this neighborhood. The support
has size at most $(z_*+1)M_V$. For any site $i$, terms whose
strong supports contain $i$ have $X\cap N_1(i)\ne\varnothing$.
Summing their norm contributions over the at most $z_*+1$ sites
of $N_1(i)$ gives
\begin{equation}\label{uni:eq:norm-conversion}
 \|V_L\|_\kappa
 \le (z_*+1)4^{M_V}
       e^{\kappa(z_*+1)M_V}\eta(V_L)
 =:C_{R_V,\kappa}\eta(V_L).
\end{equation}
The triangle inequality covers terms with the same support and
syndrome. Scalar terms shift the total energy. Equation
\eqref{uni:eq:norm-conversion} also bounds the syndrome-resolved
norm of each component perturbation by $C_{R_V,\kappa}\eta(V_L)$
throughout $0\le s\le1$.

Use the finite-size threshold $n_0$ and constants $\epsilon_0,c_1,c_2$
in the published theorem. Choose $\eta_0\le\frac{1}{8n_0}$ and
$C_{R_V,\kappa}\eta_0\le\min(\epsilon_0,\frac{1}{4c_1})$.
For $n_j\ge n_0$, the two spectral intervals in
\cite[Appendix~C, equations~(C4)--(C5)]{YinLucas} then give, after an
energy shift, $2^{k_j}$ eigenvalues in $[-\delta_j,\delta_j]$ and
the remaining eigenvalues at least $\frac34-\delta_j$, where
\[
 \delta_j\le c_2 n_j C_{R_V,\kappa}\eta(V_L)
                    e^{-\frac{\kappa c_sL}{2}}.
\]
If $n_j<n_0$, then $k_j=0$ for sufficiently large $L$, since
any component with a nontrivial logical Pauli has $n_j\ge d$.
Its perturbation has operator norm at most $n_j\eta(V_L)$.
Weyl's inequality gives a unique lowest level and a gap at least
$1-2n_j\eta(V_L)\ge\frac34$. Shift this level to zero and set
$\delta_j=0$.

Let $\delta=\sum_j\delta_j$. The eigenvalues of the full
Hamiltonian are sums of the component eigenvalues. The sums
using only the component ground states give $2^{\sum_jk_j}=2^k$
eigenvalues in $[-\delta,\delta]$. Every other sum is at least
$\frac34-\delta$. The bound on $\delta_j$ sums to
$c_2C_{R_V,\kappa}n\eta(V_L)e^{-\frac{\kappa c_sL}{2}}$.
Since $\frac{L}{\log n}\to\infty$, this tends to zero uniformly
in $s$ and the allowed perturbations. The gap is at least
$\frac34-2\delta\ge\frac12$ for large $L$ and the width is at
most $2\delta$. This proves \eqref{uni:eq:stable-band}.
\end{proof}

\begin{proof}[\normalfont\textbf{Proof of Theorem~\ref{thm:saturation}(2)}]
Every positive commuting penalty vanishes precisely on its
stabilizer $+1$ eigenspace. The common kernel is the code of
dimension $2^{k_L}$ and the joint spectrum gives gap at least one,
as in \eqref{uni:eq:exact-degeneracy}. Lemma~\ref{lem:capacity-balls} gives correctability at radius
$\varepsilon d^{\frac{1}{\beta-1}}$ for small enough $\varepsilon$.
The distance scaling $d=\Theta(L^{\beta-1})$ makes this a
radius $c_0L$. This proves \eqref{fto:eq:indistinguishability}:
in the Pauli expansion of $O$, a term anticommuting with a
check has zero compression, while a normalizing term on the
correctable region acts as a scalar. Proposition~\ref{uht:prop:completed-soundness} gives the check-generation
bound $f(w)=A_*w^2$ below $d_c=c_*L$ for the actual generating lists.
Part~(1) gives $d=\Theta(L^{\beta-1})$, which implies $d\ge c'_d L$
because $\beta\ge2$. The size $n=\Theta(L^\beta)$ gives
$L/\log n\to\infty$, and the Ahlfors upper estimate gives the
required ball bound. The generating lists have bounded
check weights and bounded qubit degree by Lemma~\ref{lem:star}
for $\beta>2$ and by the star and plaquette incidence in
Section~\ref{sec:toric-endpoint} for $\beta=2$.
Proposition~\ref{uni:prop:stability-bridge} applies to the Hamiltonian
and perturbation norm specified here. It gives an isolated manifold
of degeneracy $2^{k}$ with the width and gap estimates in
\eqref{fto:eq:band}. The width tends to zero uniformly over the
allowed perturbations.
\end{proof}

\section{Discussion}\label{sec:discussion}

The results of this paper establish a unified intrinsic-geometry
framework linking quantum coding parameters, fault-tolerant logical
operations, and zero-temperature spectral stability without reference
to an ambient Euclidean space. 
Theorem~\ref{thm:capacity} shows that uniform metric doubling and a
polynomial upper volume-growth exponent $\beta\ge2$ are sufficient to
enforce both the rate--distance tradeoff
$kd^{\frac{2}{\beta-1}}=O(n)$ and the general distance ceiling
$d=O(n^{\frac{\beta-1}{\beta}})$, while the presence of a
bounded-spread logical unitary outside $\mathrm{CH}_{h-1}$
($3\le h\le\lfloor\beta\rfloor$) tightens the distance ceiling to
\eqref{eq:joint-distance-bound}. Conversely,
Theorem~\ref{thm:saturation} demonstrates that for every
$\beta\ge2$, both general bounds can be saturated simultaneously by explicit CSS
families whose commuting-projector Hamiltonians exhibit stable quantum phase on fractal geometry under graph-local perturbations.

Several natural mathematical questions remain open. First, while
Theorem~\ref{thm:saturation} attains the general capacity intersection
at $h=2$, it remains to determine whether the gate-dependent
intersection $(a_*,b_*)$ depicted in
Figure~\ref{fig:intrinsic-capacity-landscapes} is simultaneously
attainable for higher logical orders $3\le h\le\lfloor\beta\rfloor$
and arbitrary $\beta\ge h$, together with uniform
Ahlfors-$\beta$ check connectivity and Hamiltonian stability. Second,
Theorem~\ref{thm:capacity} separates the covering hypothesis (finite
intrinsic dimension) from the upper volume exponent $\beta$, whereas
Appendix~\ref{app:polynomial-growth-hierarchy} shows that a
qualitative Clifford-hierarchy restriction requires only a uniform
upper growth envelope $\gamma(t)=o(t^{D+1})$ without doubling. Clarifying
whether the quantitative capacity bounds can be extended beyond
uniformly doubling graph families—or identifying sharp obstructions in
non-doubling regimes interpolating toward expander graphs—would
further delineate the boundary between local and nonlocal qLDPC codes.

From the perspective of quantum many-body physics, our construction
highlights a separation of scales between code distance and local
check soundness. For $\beta>2$, the code distance scales as
$d=\Theta(L^{\beta-1})$, whereas the quadratic generation bound of
Proposition~\ref{uht:prop:completed-soundness} holds up to the
subdivision scale $d_c=\Theta(L)$, yielding an isolated ground-state manifold
of degeneracy $2^{k}$ and splitting bounded by $Cn_L\eta(V_L)e^{-cL}$ in
\eqref{fto:eq:band}. Whether the soundness cutoff can be pushed beyond
the mesh scale to improve the exponential decay in the splitting is an
open problem. Similarly, although Theorem~\ref{thm:energy-barrier} in
Appendix~\ref{app:energy-barriers} establishes a diverging logical
Pauli energy barrier $\mathcal B_L=\Theta(L^{\beta-2})$ for $\beta>2$, a
growing energy barrier alone does not guarantee finite-temperature
self-correction, where entropic effects must also be controlled.

\textbf{Acknowledgment} The authors acknowledge the use of Chatgpt 6 Astra in academic writing and proof of some intermediate lemmas. The authors take full responsibility for the correctness of the main results. Lean proofs of the statements of Theorems~\ref{thm:capacity} and~\ref{thm:saturation} are available in the \href{https://github.com/Imine20/Lean_formalization_for_saturating_Intrinsic_geometry_constraints}{Github repository}.

\appendix
\addtocontents{toc}{\protect\AppendixContentsStyle}

\section{Logical energy barriers}\label{app:energy-barriers}

For the indexed generating list $\mathcal S_L$, define the syndrome
energy and the logical Pauli barrier by
\begin{equation}\label{eq:pauli-energy}
 \mathcal E_L(P)=\#\{g\in\mathcal S_L:Pg=-gP\},
\end{equation}
\begin{equation}\label{eq:logical-barrier}
 \mathcal B_L=\min_{\Gamma}\max_j\mathcal E_L(P_j),
 \quad P_0=I,\quad P_T\in\mathcal L_L,\quad
 \wt(P_jP_{j-1}^{\dagger})=1,
\end{equation}
where $\mathcal L_L$ consists of nontrivial logical Pauli
representatives. The minimum ranges over all single-qubit Pauli paths
and all nontrivial logical endpoints. The energy counts every
occurrence of a violated check in the Hamiltonian.

\begin{theorem}\label{thm:energy-barrier}
For the specified unperturbed Hamiltonians of
Theorem~\ref{thm:saturation}, the following statements hold.
\begin{enumerate}
\item For $\beta>2$, choose the Tanner data sufficiently large for
small-set boundary and coboundary expansion. Then
\begin{equation}\label{eq:barrier-scaling}
 \mathcal B_L=\Theta(N_m)=\Theta(L^{\beta-2})
             =\Theta\!\left(\frac{d}{L}\right).
\end{equation}
This choice is available within the construction.
\item For $\beta=2$, the square-lattice toric family has
$\mathcal B_L=\Theta(1)$.
\end{enumerate}
\end{theorem}

\subsection{Confinement and the final penalty list}
\label{sec:barrier-proof}
\label{fto:sec:interpretation}

\begin{proof}[Proof for $\beta>2$]
Write $L=L_m$, $\mathcal E_m=\mathcal E_{L_m}$ and $N=N_m$.
The almost-Ramanujan Cayley families and product expansion of both
local-code pairs in Section~\ref{sec:seed-data} are the structural
hypotheses of~\cite[Theorems 15 and 18]{GK}. Choose the
product-expansion constant first, using the uniform local-code
existence result at rates in $[\frac{1}{8},\frac{7}{8}]$, then take
the available degree sufficiently large for Theorem~18. This gives
small-set expansion in both directions.

Each seed check count is $\Theta(N)$, so the normalized syndrome
bounds give unnormalized bounds with uniform positive constants.
Changing to the support-minimal tensor bases applies an invertible
matrix to each local syndrome block of size at most $\Delta^2$.
That matrix and its inverse change Hamming weight by at most a
constant factor. Thus there are constants $a_0,b_0>0$ independent
of $m$ such that
\begin{equation}\label{eq:seed-confinement-barrier}
 \begin{split}
 \wt(H_Z^0 e)&\ge a_0\min_{u\in\operatorname{im}((H_X^0)^{\mathsf T})}
                          \wt(e+u),\\
 \wt(H_X^0 e)&\ge a_0\min_{u\in\operatorname{im}((H_Z^0)^{\mathsf T})}
                          \wt(e+u),
 \end{split}
 \qquad \wt(e)\le b_0N.
\end{equation}
This basis change preserves the local row spaces, the labeled faces,
and the four vertex parts of the underlying complex.

Write $\mathcal E_{\rm sub}$ and $\mathcal B_{\rm sub}$ for the
energy and barrier of the original subdivided list. To compare
with the seed code in the $X$ sector, use the dual repetition
maps of Section~\ref{sec:subdivision} and put $P_X=(F_1^Z)^{\mathsf T}$.
It takes the parity on each $X$-spoke star, so a single data-bit
flip changes at most one seed bit. Transposing the two dual
incidence identities gives
\[
 \begin{aligned}
  H_Z^0P_X &= (F_0^Z)^{\mathsf T}H_Z^{\rm sub},\\
  P_X(H_X^{\rm sub})^{\mathsf T}
    &=(H_X^0)^{\mathsf T}(F_2^Z)^{\mathsf T}.
 \end{aligned}
\]
The first equality sums syndromes within disjoint $Z$ check
blocks and therefore gives
$\wt(H_Z^0P_Xe)\le\wt(H_Z^{\rm sub}e)$.
Thus $P_X$ sends subdivided $X$ cocycles and stabilizers to their
seed counterparts. A star $T_q^X$ meets the dual star $T_q^Z$ only
at $q$ and is disjoint from the dual stars
of other qubits, so $P_XF_1^X=I$. Since $F_1^X$ is surjective on
logical classes, $P_X$ preserves nontriviality of the subdivided
logical endpoint.

Along a projected $X$ path, consider the reduced seed weight
\[
 r(e)=\min_{u\in\operatorname{im}((H_X^0)^{\mathsf T})}\wt(e+u).
\]
It starts at zero and changes by at most one per step. The
nontrivial terminal seed logical has zero syndrome and reduced
weight greater than $b_0N$. Otherwise its minimum-weight
representative would violate \eqref{eq:seed-confinement-barrier}.
Thus the path passes through a reduced weight $\lfloor b_0N\rfloor$.
A representative of that weight has the same seed syndrome by
CSS orthogonality, so \eqref{eq:seed-confinement-barrier} gives
syndrome weight at least $a_0\lfloor b_0N\rfloor$ at that step.
The subdivided syndrome has at least this weight.

The same projection works in the $Z$ sector upon interchanging
$X$ and $Z$. A mixed Pauli path projects to a pure path to a
nontrivial logical in at least one sector, after deleting steps
that are identities in that sector. Keeping one sector can only
decrease the syndrome weight. It follows that for a uniform $c>0$
and sufficiently large $N$,
\begin{equation}\label{eq:subdivision-barrier}
 \mathcal B_{\rm sub}\ge cN.
\end{equation}

For the upper bound, use the appropriate repetition-star lift of
Section~\ref{sec:subdivision} on a nontrivial pure seed logical
of weight at most $N$. Complete one star at a time, flipping its
central qubit and then filling each of its bounded number of
spokes consecutively. By the grid incidence in \eqref{eq:submat},
an interior opposite-type check on a spoke of a completed star
sees two selected neighbors. An interior opposite-type check
away from the star sees none of its selected sites. Thus a completed star has
syndrome only at original opposite-type seed checks. While a
star is being filled, the selected sites on any incomplete spoke
form an interval from the center, possibly just the center itself.
Only the end of this interval can contribute an internal defect.
The number of spokes per star is bounded, giving $O(1)$ additional
defects.
There are $O(N)$ original opposite-type checks, hence this path
gives $\mathcal B_{\rm sub}\le CN$ uniformly in $L$.

At each carrier center $v$, let $t_v$ be the number of original
indexed subdivided checks and $a_v(P)$ the number of those checks
that anticommute with $P$. The checks at a center have the same
Pauli type by Lemma~\ref{lem:star}. Its incidence count
$t_v\le D_{\rm sub}|Q_v|$ gives $t_v\le R$ for a uniform $R\ge1$. A pair product is violated exactly
when its constituent syndrome bits differ. The omitted identity
products have equal constituent bits and contribute zero. Hence
\begin{equation}\label{eq:final-energy-comparison}
 \begin{split}
 \mathcal E_{\rm sub}(P)&=\sum_v a_v(P),\\
 \mathcal E_m(P)&=\sum_v\bigl[a_v(P)+a_v(P)(t_v-a_v(P))\bigr],\\
 \mathcal E_{\rm sub}(P)&\le\mathcal E_m(P)\le R\mathcal E_{\rm sub}(P).
 \end{split}
\end{equation}
For $a_v(P)>0$, the last inequality uses
$1+t_v-a_v(P)\le t_v\le R$. Repeated identical rows remain separate
penalties in~\eqref{fto:eq:hamiltonian}.

The two lists act on the same qubits and generate the same stabilizer
group, so they have the same admissible logical paths. Applying
\eqref{eq:final-energy-comparison} along every path gives
\begin{equation}\label{eq:barrier-comparison}
 \mathcal B_{\rm sub}\le\mathcal B_L\le R\mathcal B_{\rm sub}.
\end{equation}
Using $N_m=\Theta(L_m^{\beta-2})$ completes the proof.
\end{proof}

\begin{proof}[Proof for $\beta=2$]
Use the star and plaquette list of Section~\ref{sec:toric-endpoint}.
Starting from the identity, apply $Z$ to consecutive edges of a
coordinate loop. Before the loop closes, the open segment violates
the two endpoint stars. The completed loop is a nontrivial logical
and has zero syndrome. On the other hand, any nonidentity
single-qubit Pauli on the periodic square lattice with $L\ge3$
violates at least two listed checks. Thus $\mathcal B_L=2$ for
these sizes.
\end{proof}

\section{Clifford-hierarchy bounds from uniform volume growth}
\label{app:polynomial-growth-hierarchy}

The spread bound determines a single separation scale for the
hierarchy argument. Section~\ref{app:subsec:uniform-separated-covers}
uses the upper volume-growth envelope to construct a cover at
that scale with uniformly bounded pieces. Section~\ref{app:subsec:polynomial-logical-bound}
bounds the size of each buffered piece and applies cleaning and
commutators once the distance exceeds that bound.
Corollary~\ref{app:cor:admissible-order} then gives the asymptotic
restriction on $h$ accompanying Theorem~\ref{thm:capacity}.

\subsection{Uniform separated covers}
\label{app:subsec:uniform-separated-covers}

For a family of finite graphs, take a common nondecreasing
upper envelope $\gamma$ with
\[
 \gamma(t)\ge\sup_m\sup_{v\in V(G_m)}|B_{G_m}(v,t)|.
\]
A family of sets is called $r$-separated here if distinct members
have graph distance greater than $r$. All distances, including those
between subsets of a subgraph, are measured in the original graph.
If the connectivity graph has several components, the constructions
below are applied in each component; sets in different components
have infinite distance.

\begin{lemma}
\label{app:lem:uniform-colored-cover}
Let $D\ge1$ be an integer. Suppose $\gamma(t)<\infty$ for every
$t\ge1$ and
\[
 \lim_{t\longrightarrow\infty}\frac{\gamma(t)}{t^{D+1}}=0.
\]
For each integer $r\ge1$, there is a finite number $F(r)$, independent
of $m$, and a partition
\[
 V(G_m)=Q_0\sqcup\cdots\sqcup Q_D
\]
such that each $Q_i$ is a union of $r$-separated pieces of diameter at
most $F(r)$.
\end{lemma}
\begin{proof}
Put $N=D+1$, $s=16N^3r$, and $b_*=2s$. We use Papasoglu's
annular-separator induction~\cite[Lemma~2.3]{PapasogluGrowth}
with constants chosen to control radius-$s$ multiplicity, the
number of cover members met by any ambient radius-$s$ ball.
Define
\[
 c_1=(4b_*)^{-1},\qquad
 c_j=\frac{c_{j-1}}{8b_*4^{j-1}}\quad(2\le j\le N).
\]
Choose an integer $a\ge N$ so that $n_0=4^ab_*$ satisfies
$\gamma(n_0)\le c_N n_0^N$. Such a choice exists by the growth
hypothesis and is uniform in $m$.

Fix integers $u\ge j\ge1$ and a radius $t=4^u b_*$. Suppose every
ambient ball of radius $t$ meets a subset $X$ in at most $c_jt^j$
points. We show by induction on $j$ that $X$ has a cover by sets of diameter
at most $2t$ and radius-$s$ multiplicity at most $j$. Here a
component at step $b_*$ consists of points joined in $X$ by
successive moves of length at most $b_*$. For $j=1$, any such
component of diameter greater than $2t$ would give a chain from
a point $v$ to a point outside $B(v,t)$. A chain without repeated
vertices has at least $\frac{t}{b_*}$ vertices in the ball before its
first exit, contradicting $c_1t=\frac{t}{4b_*}$. The components
themselves give the cover since they are separated by more than
$b_*=2s$.

For $j>1$, choose a minimum-cardinality $Y\subseteq X$ for which the
step-$b_*$ components of $X\setminus Y$ have diameter at most $2t$. We claim
that every ball of radius $\frac{t}{4}$ meets $Y$ in at most
$c_{j-1}(\frac{t}{4})^{j-1}$ points. Around the center of such a ball, take
$\frac{t}{4b_*}$ disjoint closed annuli of width $b_*$, starting at
radius $\frac{t}{4}$ and spacing their starting radii by $2b_*$. They
all lie in the radius-$t$ ball. Some annulus meets $X$ in at most
\[
 \frac{4b_*}{t}c_jt^j=\tfrac12 c_{j-1}(\frac{t}{4})^{j-1}
\]
points. Let $A$ be that annulus and $v$ the center of the ball.
Replace the deletion set by
$(Y\setminus B(v,\frac{t}{4}))\cup(X\cap A)$.
A component meeting a restored point stays on the inner side of
the annulus because a step of length at most $b_*$ cannot cross the
deleted closed annulus of width $b_*$. It lies in $B(v,t)$ and
has diameter at most $2t$. Components meeting no restored point
lie in old components. If the claimed bound on
$|Y\cap B(v,\frac{t}{4})|$ failed, the replacement would be a
smaller admissible deletion set. Apply induction to $Y$ at scale $\frac{t}{4}$ and add the
step-$b_*$ components of $X\setminus Y$. The latter contribute
at most one additional member in each radius-$s$ ball.

Apply this claim to $X=V(G_m)$ with $t=n_0$ and $j=N$ to obtain
a finite cover $\mathcal U$ with the required diameter and
multiplicity. We now convert it to separated colors.

Set
\[
 U^+=\{x:\dist(x,U)<s\},\qquad
 w_U(x)=(s-\dist(x,U))_+.
\]
On components disjoint from $U$, take $w_U=0$. The distance to
$U$ is $1$-Lipschitz on every component it meets, so $w_U$ is
$1$-Lipschitz. It is positive exactly on $U^+$ and equals $s$ on
$U$. By the multiplicity bound, at most $N$ weights are positive
at any point.

For each nonempty index set $E\subseteq\mathcal U$ with $|E|\le N$,
put
\[
 A_E=\left\{x:\min_{U\in E}w_U(x)-\max_{U\notin E}w_U(x)
                  \ge\frac{s}{N}\right\},
\]
where the maximum over an empty index set is zero. At any point,
the positive weights can be ordered as $s=w_1\ge\cdots\ge w_k>0$,
with $k\le N$ and $w_{k+1}=0$. Their successive gaps sum to $s$,
so a gap of at least $\frac{s}{N}$ gives an initial index set $E$
with $x\in A_E$.

Color $A_E$ by $|E|-1$. For distinct index sets $E,E'$ of the
same size, choose $U\in E\setminus E'$ and $V\in E'\setminus E$.
Then $w_U-w_V\ge\frac{s}{N}$ on $A_E$ and
$w_U-w_V\le-\frac{s}{N}$ on $A_{E'}$. The difference is
$2$-Lipschitz, so the sets are at distance at least $\frac{s}{N}>r$.
Also $A_E\subseteq U^+$ for each $U\in E$, giving
$\diam A_E\le2n_0+2s$.
Discard empty sets and assign each vertex to the first set $A_E$
containing it, in an arbitrary fixed ordering. This makes a partition
without increasing diameters or decreasing same-color separation.
Taking $F(r)=2n_0+2s$ proves the lemma.
\end{proof}

The lemma gives a uniform asymptotic-dimension bound. For any chosen
separation scale $r$, the diameter bound $F(r)$ is finite and
independent of the family member. The distance cutoff and the
hierarchy bound below each use $F$ at one such scale.

The same cover explains the lower-dimensional cutoff for a nontrivial
code. If the common envelope satisfies $\gamma(t)=o(t^2)$, take
$D=1$ and $r=3$ in the lemma. Every piece has at most
$M_1=\lceil\gamma(\max\{1,F(3)\})\rceil$ vertices. Were $d>M_1$,
each piece would be correctable; same-color separation and
Lemma~\ref{const:lem:separated-union} would make both color classes
correctable. By Lemma~\ref{const:lem:cleaning}, any logical Pauli
has a representative supported in $Q_1$. Correctability of $Q_1$
makes its logical action scalar by Lemma~\ref{const:lem:pauli-correctability},
contradicting $k\ge1$. Thus $d\le M_1$ uniformly. In particular this applies to uniform polynomial upper
growth of any exponent below two.

\subsection{A finite distance threshold for the logical hierarchy}
\label{app:subsec:polynomial-logical-bound}

\begin{proposition}
\label{app:prop:polynomial-logical-bound}
Let $D\ge1$ be an integer. Suppose a family of qubit stabilizer codes,
with specified generating sets and connectivity graphs $G_m$, admits
a common finite nondecreasing growth envelope $\gamma$ with
\[
 |B_{G_m}(v,t)|\le\gamma(t)\quad(t\ge1),\qquad
 \gamma(t)=o(t^{D+1}).
\]
Let $U_m$ preserve the complete codespace and have spread at
most a common finite constant $\sigma$. There is a finite threshold
$M$, depending only on $\gamma,D,\sigma$, such that
\[
 d_m>M\quad\Longrightarrow\quad\overline U_m\in\mathrm{CH}_D.
\]
In particular, if $d_m\longrightarrow\infty$, this conclusion holds for
all sufficiently large $m$. Neither doubling nor a lower volume bound
is required.
\end{proposition}
\begin{proof}
Choose the separation scale from the spread by setting
\[
 \sigma_0=\max\{1,\lceil\sigma\rceil\},\qquad
 b=2^{D-1}\sigma_0,\qquad r=2b+2,
\]
and apply Lemma~\ref{app:lem:uniform-colored-cover} at scale $r$.
For a disconnected graph, take unions of like colors across
components.
For each piece $B$, choose a vertex in $B$. Its graph
$b$-neighborhood lies in a ball of radius $F(r)+b$ around that
vertex, so
\[
 |N_b(B)|\le\gamma\!\left(\max\{1,F(r)+b\}\right).
\]
Thus one may take the explicit finite threshold
\[
 M=\left\lceil\gamma\!\left(\max\{1,F(r)+b\}\right)\right\rceil.
\]
If $d_m>M$, each $N_b(B)$ is correctable by
Lemma~\ref{const:lem:pauli-correctability}. Distinct buffered pieces
of one color have distance greater than $r-2b=2$. Their union is
correctable by Lemma~\ref{const:lem:separated-union}. Consequently
$Q_0$ and each $N_{2^{j-1}\sigma_0}(Q_j)$ for $1\le j\le D$ are
correctable, since $2^{j-1}\sigma_0\le b$ and correctability passes
to subsets. Lemma~\ref{const:lem:buffered-hierarchy} now gives
$\overline U_m\in\mathrm{CH}_D$. All chosen quantities are uniform
in $m$.
\end{proof}

\begin{corollary}
\label{app:cor:admissible-order}
Suppose $|B_{G_m}(v,t)|\le C_bt^\beta$ uniformly, with
$\beta\geq2$, and $U_m$ are codespace-preserving with uniformly bounded spread. If $d_m\longrightarrow\infty$ and a fixed integer
$h\ge3$ satisfies
\[
 \overline U_m\notin\mathrm{CH}_{h-1}
\]
for arbitrarily large $m$. Then $h\le\lfloor\beta\rfloor$.
\end{corollary}
\begin{proof}
Put $D=\lfloor\beta\rfloor$ and $\gamma(t)=C_bt^\beta$. Since
$\beta<D+1$, this envelope satisfies the proposition. If $h>D$, then
$D\le h-1$. The proposition and
nesting of the Clifford hierarchy imply
$\overline U_m\in\mathrm{CH}_D\subseteq\mathrm{CH}_{h-1}$ for all
sufficiently large $m$, a contradiction.
\end{proof}

For a family with diverging distance, this gives the necessary
order bound in Theorem~\ref{thm:capacity}(2). For an individual
code, the hierarchy implication above requires distance greater
than $M$. The argument
extends the geometric input of the intrinsic gate bound in
\cite[Theorem~9]{Intrinsic} while retaining its cleaning and
commutator mechanism. It supplies a qualitative hierarchy bound;
the quantitative capacity estimate uses the separate occupation
and lattice-map argument in Section~\ref{const:sec:gaussian}.

\end{document}